\documentclass[a4paper,11pt]{article}
\usepackage{jcappub} % for details on the use of the package, please see the JINST-author-manual
\usepackage{lineno}
\usepackage[normalem]{ulem}
\usepackage{xcolor}
\newcommand{\Mpc}[1]{\ensuremath{#1 \, \mathrm{Mpc}/h}}
\newcommand{\cmg}[1]{\ensuremath{#1 \, \mathrm{cm^2/g}}}
\newcommand{\Msun}[1]{\ensuremath{#1 \, \mathrm{M_\odot}/h}}

\newcommand{\dSIDM}[3]{\ensuremath{\mathrm{d}_{#1,#2}\text{-}#3}}
\arxivnumber{2612.02780} % Only if you have one
\title{\boldmath Cosmological N-Body Simulations of Dissipative
Self-Interacting Dark Matter}

\author[a,1]{Yash Koushal\note{Corresponding author.},}
\author[a]{Arka Banerjee}
\author[a]{and Susmita Adhikari}
\affiliation[a]{Indian Institute of Science Education and Research, Pune, Maharashtra, 411008, India}
\emailAdd{yash.koushal@students.iiserpune.ac.in, arka@iiserpune.ac.in, susmita@iiserpune.ac.in}

\abstract{We present the first-ever large-volume cosmological N-body simulations of dissipative self-interacting dark matter (dSIDM) and study the impact on structure formation and halo evolution. Our implementation includes both elastic and inelastic self-scattering, with the latter dissipating kinetic energy during particle interactions. The model has three parameters: the elastic self-interaction cross-section $\sigma/m$, the inelastic self-interaction cross-section $\sigma^\prime/m$, and the threshold velocity $v_{\rm th}$. We explore the interplay of these parameters and analyze their impact on both halo properties and large-scale observables, including the power spectrum, the halo mass function, density profiles, and stacked weak-lensing signals. Crucially, our cosmological simulations include halo environment, accretion, and mergers self-consistently; these may have additional contributions to the dissipative evolution of dark matter halos. We find that these effects enhance dissipation and drive more rapid gravothermal evolution. This leads to an earlier, stronger core collapse, with substantially denser central regions and a pronounced suppression of density at intermediate radii. The increased central mass concentration also enhances the small-scale weak-lensing signal, producing measurable differences relative to CDM and elastic SIDM (eSIDM). Our results demonstrate that weak-lensing measurements of cluster-mass halos provide a sensitive probe of dissipative dark matter physics and will enable stringent constraints on parts of the dSIDM parameter space.}

\begin{document}
\maketitle
\flushbottom

\section{Introduction}
 Constraining the microphysical properties of dark matter has been a central problem in modern cosmology. This has motivated a wide range of probes, including performing terrestrial experiments like XENON10~\cite{XENON:2007uwm} and DAMIC~\cite{DAMIC:2011khz} for direct detection, observing its effect on locations that have highly dense dark matter regions, such as near the center of our galaxy~\cite{Daylan:2014rsa, Abazajian:2020tww}, or observing the impact of these properties on structure formation and evolution of the Universe~\cite[see, e.g.][and references therein]{Buckley:2017ijx, Ferreira:2020fam, Eberhardt:2025caq, LSSTDarkMatterGroup:2019mwo, Adhikari:2022sbh, Nadler:2026waz}. Exciting advances in observational techniques have enabled increasingly precise probes of dark matter through cosmic structures: surveys such as the Dark Energy Survey (DES)\footnote{https://www.darkenergysurvey.org/} \cite{DES:2005dhi, DES:2016jjg} and Pan-STARRS\footnote{https://www2.ifa.hawaii.edu/research/Pan-STARRS.shtml} \cite{chambers2019panstarrs1surveys} have expanded the census of ultrafaint satellite galaxies \cite{DES:2015zwj, DES:2015txk, Koposov:2015cua, Laevens:2015kla, 2015ApJ...802L..18L, DES:2019ltu, DES:2019vzn} in the Local Group, which helps in testing the $\Lambda$CDM model \cite{Wheeler_2015}, while radio observations have provided H\textsc{I} rotation curves and mass models for nearby dwarf galaxies \cite{Oh:2010mc, Ott:2012ip, Oh:2015xoa, Lelli:2016uea}. Beyond the Local Group, Dark Energy Camera \cite{DES:2015wtr} and Subaru Hyper Suprime-Cam\footnote{https://www.naoj.org/Projects/HSC/} \cite{Miyazaki:2002wa, 2018PASJ...70S...1M} have identified faint satellite, low-surface-brightness, and ultra-diffuse galaxies \cite{2015ApJ...812L..13S, 2016ApJ...828L...5C, 2016ApJ...823...19C, Koda:2015gwa, MIHOS, Munoz, vanDokkum:2014cea, 2018ApJ...855..142E}, while weak-lensing observations provide an additional probe of dark matter on galaxy and cluster scales \cite{Adhikari:2024aff, DES:2021qzb}. Upcoming surveys such as the Legacy Survey of Space and Time (LSST)\footnote{https://www.lsst.org} \cite{LSSTScience:2009jmu}, together with Euclid\footnote{https://euclid.caltech.edu/} \cite{laureijs2011eucliddefinitionstudyreport} and eROSITA\footnote{https://erosita.mpe.mpg.de/} \cite{eROSITA:2020emt}, will further expand these measurements and improve statistical constraints on dark matter models \cite{LSSTDarkMatterGroup:2019mwo}.

On large scales, the $\Lambda$CDM model has successfully explained observations from the Cosmic Microwave Background (CMB) \cite{Planck:2018vyg} and the clustering of galaxies and matter \cite{LSSTDarkEnergyScience:2018bov}. While on small scales, that is, scales smaller than the size of typical dark matter halos, the $\Lambda$CDM model struggles \cite{Bullock:2017xww}. It fails to explain 1) the core-cusp problem \cite{deBlok:1997zlw, deBlok:2001hbg, vandenBosch:1999ka, KuziodeNaray:2007qi}, 2) the missing satellite problem \cite{Klypin:1999uc, Moore:1999nt}, 3) the Too-Big-To-Fail problem \cite{Boylan-Kolchin:2011qkt, Boylan_Kolchin_2012, Papastergis:2014aba}, and 4) diversity of the galaxy rotation curve problem \cite{deBlok:2001hbg, Simon:2004sr, Adams_2014, Kuzio_de_Naray_2010, Oman:2015xda}.
In CDM+baryon simulations, bursty star formation and supernova feedback can alleviate the core-cusp problem; however, for halos below $10^8\mbox{-}10^9 \, \rm M_\odot$, supernova feedback provides insufficient energy over the halo's formation history to flatten the cuspy density profile \cite{2012ApJ...759L..42P}. Moreover, CDM+baryon simulations fail to reproduce observed local compact dwarf galaxies \cite{2018MNRAS.473.4392S, Jiang:2018iut, 2019MNRAS.487.1380G} and the diversity of galaxy rotation curves observed in Milky Way satellites \cite{Oman:2015xda, Ren:2018jpt,2018MNRAS.473.4392S, Kaplinghat:2019dhn, Sales:2022ich, Roper_2023}.

Dark Matter self-interaction was originally proposed to address small-scale discrepancies between CDM simulations and observations. Self-interacting Dark Matter (SIDM) assumes that dark matter particles interact with one another through a non-gravitational force, while their interaction with baryons can be much weaker. This allows self-interactions to modify the structure of dark matter halos without significant dark matter-baryon scattering \cite{Spergel:1999mh, Tulin:2017ara, Adhikari:2022sbh}. Dark matter self-interactions naturally arise from the dark sector containing mediator particles: a heavy mediator can give rise to elastic, approximately isotropic scattering, whereas a light mediator, such as a dark scalar or dark photon, can produce velocity- and angle-dependent interactions \cite{Feng:2009mn, Ibe:2009mk, Tulin:2013teo}, but a light mediator is not always necessary for a dark matter model that produces a large velocity dependent self-interaction cross-section \cite[][and references therein]{Adhikari:2022sbh}. Self-interaction redistributes matter within a dark matter halo, thereby altering its density and velocity profile. The CDM halo has a cold and cuspy central region; it shows a positive velocity-dispersion gradient in the inner regions and a negative gradient in the outer regions, with a peak in the middle. In elastic SIDM, the energy from the middle hot region of the halo flows inward to thermalize the inner regions, forming the expanding constant-density core at the center of the halo, and reduces the number of subhalos through drag and evaporation within the host halo \cite{Spergel:1999mh, Tulin:2017ara, Adhikari:2022sbh}. Current constraints rule out a large velocity-independent self-interaction cross-section that suppresses subhalo abundance \cite{2012MNRAS.423.3740V, 2016MNRAS.461..710D, Kaplinghat:2015aga, Randall:2008ppe, Kim:2016ujt, Zeng:2021ldo}. Although the missing-satellite problem is no longer a problem \cite{DES:2015zwj, 2018MNRAS.473.2060J, DES:2020fxi, Kim:2017iwr, Tulin:2017ara, Adhikari:2022sbh}. The too-big-to-fail problem is also solved with the constant elastic scattering cross-section of $\sim \cmg{1}$ \cite{2012MNRAS.423.3740V, Rocha:2012jg, 2013MNRAS.431L..20Z, Elbert:2014bma, Tulin:2017ara, Adhikari:2022sbh, Kaplinghat:2019svz}. Moreover, diversity of rotation curves in dwarf galaxies can be explained by SIDM with a moderate or large scattering cross-section \cite{Oman:2015xda, Robertson:2017mgj, Ren:2018jpt, Kamada:2016euw, 2017MNRAS.468.2283C, Tulin:2017ara, Sameie:2019zfo, Adhikari:2022sbh, Roberts:2024uyw, Zavala:2019sjk, Zeng:2024xty}. The self-interacting cross section has been constrained in various studies, such as $\sim \cmg{0.1}$ in the study of galaxy clusters \cite{Kaplinghat:2015aga, Elbert:2016dbb}, $ \sigma/m < \cmg{0.13}$ with $95\%$ confidence level \cite{Andrade:2020lqq}, $\sigma/m < \cmg{0.35}$ \cite{Sagunski:2020spe}, and $\sigma/m < \cmg{0.613}$ from strong lensing and stellar kinematics \cite{ODonnell:2025pkw}. Elastic SIDM phenomenology has been extensively explored \cite{ Zhang:2024fib, Yang:2020iya, Yang:2022mxl, Nadler:2022dvo, Nadler:2023nrd, Nadler:2024kyz, Nadler:2025jwh, Gurian:2025zpc, Rahimi:2022ymu, Sirks:2021rzt, Sagunski:2020spe, Banerjee:2019bjp, Robertson:2015faa, Robertson:2018anx, Robertson:2017igt, Robertson:2022pjy, Roberts:2024uyw, Gad-Nasr:2023gvf, Jiang:2022aqw, Nishikawa:2019lsc, Kong:2025irr, Zier:2026esu, Despali:2025koj, Mace:2025fuz}, while parametric model for self-interacting dark matter has also been tested \cite{Yang:2024uqb, Raut:2026asu}.

Once the core expands past the velocity dispersion peak, subsequent scattering causes heat to flow outward from the inner region due to the outer negative gradient. This loss of kinetic energy leads to no support against the gravitational force. The halo begins to contract, allowing more energy to be transferred outward and triggering a runaway process called ``gravothermal collapse" \cite{Lynden-Bell:1968awc, Lynden-Bell:1980xip}. A finite, self-gravitating system has a negative heat capacity; the loss of energy would increase the temperature, produce a more cuspy density profile, and lead to a velocity dispersion higher than that of the central region of a CDM halo. SIDM halos eventually core-collapse over time. The above-mentioned constraints cannot explain core formation at dwarf scales and the existence of compact dwarf galaxies. The cuspy centers in ultrafaint dwarfs require that core collapse occur within Hubble time \cite{Turner:2020vlf, Shah:2023qcw, Fischer:2026ryr}. These constraints on the constant elastic scattering cross-section of SIDM will not cause core collapse within the Hubble time. This motivates SIDM models with velocity-dependent elastic cross-sections \cite{Banerjee:2019bjp, Nadler:2020ulu, Bhattacharyya:2021vyd, Yang:2022hkm, 2026arXiv260123264E, Fischer:2025rky, Gad-Nasr:2023gvf, Turner:2020vlf, Zeng:2021ldo, Zeng:2023fnj} or with inelastic scattering, which could accelerate ``gravothermal collapse".

From a particle-physics perspective, SIDM can involve inelastic self-interactions (specifically, dissipative ones) \cite{SpierMoreiraAlves:2010err, Kaplan:2009de, Cyr-Racine:2012tfp, Foot:2014uba, Schutz:2014nka, Boddy:2016bbu, Finkbeiner:2014sja, Blennow:2016gde, Das:2017fyl, Gresham:2018anj, Cyr-Racine:2021oal, 2021MNRAS.500.1531C} and these interactions typically involve a more complex ``dark sector" with multiple components. These include multiple-state dark matter with a small energy gap or small mass splitting \cite{Das:2017fyl, Alvarez:2019nwt, Braaten:2018xuw}, the twin Higgs model \cite{Chacko:2005un, Chacko:2016hvu}, and atomic dark matter \cite{Mohapatra:2000qx, Mohapatra:2001sx, Foot:2004pa, Kaplan:2009de}. Dissipative self-interactions can accelerate the gravothermal evolution of halos and may lead to the formation of dense central cusps, potentially explaining the cuspy profiles of dwarf galaxies.  
Two-component inelastic dark matter simulations in which the dominant process was exothermic have been considered in the literature \cite{Todoroki:2017pdh, Vogelsberger:2018bok, Low:2025llz}. However, endothermic two-state up-scattering has also been explored in idealized hydrodynamical simulations of merging galaxy clusters such as El Gordo to prevent excessive core flattening during major collisions \cite{Valdarnini:2026cio}. The alternative approach includes dissipative SIDM cosmological hydrodynamic zoom-in simulations of dwarf galaxies on FIRE-2 \cite{Shen:2021frv, Shen:2022opd} with a constant fraction of kinetic energy loss. A similar dissipative model was considered in the frequent small-angle self-interaction (fSIDM) framework \cite{Schmidt:2026hmn}. Moreover, highly dissipative, self-interacting dark matter is known to form exotic substructures, such as dark disks and dark stars \cite{Fan:2013bea, Fan:2013tia, Fan:2013yva, Randall:2014kta, Foot:2013vna, Foot:2014uba, Foot:2016wvj, Chang:2018bgx}. 

Here, we explore the dissipative Self-Interacting Dark Matter (dSIDM) model and compare it with the well-studied Cold Dark Matter (CDM) and elastic Self-Interacting Dark Matter (eSIDM). Here, the eSIDM model is assumed to have a constant, velocity-independent self-interacting cross-section, but a similar comparison can be made with a velocity-dependent cross-section. The dSIDM model considered here involves two dark matter states. The lighter dark matter particles can undergo inelastic scattering, producing the heavier state. Its subsequent decay into the lighter state releases energy in the form of light or massless dark-sector particles, which escape the halo without reabsorption. This energy loss makes the self-interactions dissipative. The dSIDM model is characterized by three parameters: the elastic cross-section ($\sigma/m$), the inelastic cross-section ($\sigma^\prime/m$), and the threshold velocity ($v_{\rm th}$), whose implementation is described in Section~\ref{dSIDM}.  Dissipative SIDM models have not been studied as extensively in the structure formation literature as the elastic models; thus, their full phenomenology requires further exploration. Previous studies of dSIDM have mainly considered isolated halos, semi-analytical fluid models, or zoom-in simulations. In particular, the dSIDM model considered in our work has been implemented using a semi-analytical fluid model calibrated with isolated and cosmological N-body simulations \cite{Essig:2018pzq}, while the same framework is used to constrain dissipative dark matter using weak-lensing observations of galaxy clusters~\cite{Adhikari:2024aff}. N-body simulations for this model have also been performed for isolated NFW halos~\cite{Huo:2019yhk}. However, to our knowledge, no large-volume cosmological N-body study of this dSIDM model that can follow the evolution of a statistically representative population of halos has been performed. A cosmological N-body treatment captures the full assembly history of halos, including continuous mass accretion, hierarchical mergers, and environmental processes such as tidal stripping and the disruption of satellite halos within massive hosts. These processes dynamically reshape halo potential wells and are difficult to capture simultaneously in isolated-halo calculations. This motivates a cosmological study of dSIDM to investigate how dissipative self-interactions operate within the evolving halo population and shape halo structure and large-scale matter clustering (see also \cite{Nunes:2026wfg} for cosmological $N$-body studies of nonlinear matter clustering and velocity fields in other nonstandard dark matter scenarios).

In this work, therefore, we perform large-volume cosmological simulations of dSIDM, alongside CDM and eSIDM simulations for comparison. The paper is organized as follows. In Section \ref{dSIDM}, we describe the implementation of dSIDM in our simulations, followed by a discussion of the relevant physical timescales in Section \ref{sec:t_diss}. Section \ref{Simulation} provides an overview of the large-volume cosmological simulations. We present our results in Section \ref{sec:Result}, beginning with the evolution and structure of an individual massive halo, followed by the halo mass function and the average structural properties of cluster-scale halos. In Section \ref{sec: Weaklensing}, we compare the predicted weak-lensing signals of our simulated cluster-mass halos with observational measurements. Finally, we summarize our findings and discuss their implications in Section \ref{sec: con}.

\section{Implementation of dissipative Self-Interacting Dark Matter (dSIDM)}
\label{dSIDM}
The dissipative Self-Interacting Dark Matter is assumed to exist in two states \raisebox{1pt}{$\chi$} and \raisebox{1pt}{$\chi^\prime$} with a small mass splitting \cite{Finkbeiner:2007kk, Finkbeiner:2014sja, Schutz:2014nka, Alvarez:2019nwt, Huo:2019yhk}, coupled by a light force mediator \cite{Feng:2009hw, Tulin:2013teo}. Let the mass of \raisebox{1pt}{$\chi^\prime$} be slightly greater than that of \raisebox{1pt}{$\chi$}. Various permutations on the initial abundance of these states have been studied in the literature \cite{Vogelsberger:2018bok}.
However, in this work, the initial abundance, i.e., the fraction of dark matter in either of the two states at the very beginning of the simulation, of the heavier dark matter particle (\raisebox{1pt}{$\chi^\prime$}) is considered to be negligible compared to the lighter particle (\raisebox{1pt}{$\chi$}) \cite{Batell:2009vb, Blennow:2016gde}. Two possible interactions between these dark matter particles that can take place inside a dark matter halo are 1.) \raisebox{1pt}{$\chi\chi \rightarrow \chi\chi $} and 2.) \raisebox{1pt}{$ \chi\chi \rightarrow \chi^\prime \chi^\prime$}. Furthermore, the heavier mass state \raisebox{1pt}{$\chi^\prime$} is hence produced in the second kind of interaction, decays promptly to the lighter particle \raisebox{1pt}{$\chi$}, emitting a massless species that need not be a Standard Model particle; rather, it could be a light dark particle (e.g., a dark photon). This massless particle then escapes the halo without reabsorption. A dark-sector particle ensures that it will not heat the intergalactic medium. Thus, energy is lost in the case of the second kind of scattering. The latter interaction is only possible if the kinetic energy of the two incoming \raisebox{1pt}{$\chi$} particles is greater than twice the mass splitting of the two states:
\begin{equation}
    \frac{1}{4}m_{\chi}v^2_{\rm rel}>2(m_{\chi^\prime}-m_{\chi})c^2\,,
    \label{eq:eq1}    
\end{equation}
where $v_{\rm rel}\equiv \lvert{\vec{v_1}-\vec{v_2}}\rvert$ is the relative velocity between the two scattering particles, $m_{\chi}$ is the mass of the \raisebox{1pt}{$\chi$} while $m_{\chi^\prime}$ is the mass of the \raisebox{1pt}{$\chi^\prime$} and c is the speed of light. This will enable us to define a threshold velocity ($v_{\rm th}$) as follows:
\begin{equation}
    v_{\rm th} \equiv c\sqrt{2(m_{\chi^\prime}-m_{\chi})/m_{\chi}}\,.
    \label{eq2}
\end{equation}
A particle has a finite probability of experiencing inelastic/dissipative scattering if and only if the relative velocity of the incoming particle is greater than twice the threshold velocity, i.e., $v_{\rm rel}>2v_{\rm th}$ from Eq. \ref{eq:eq1}.
To simulate the dSIDM model, we use the ``probabilistic" Monte Carlo algorithms, which have been developed extensively and used for various SIDM models \cite{2011MNRAS.415.1125K, 2012MNRAS.423.3740V, Rocha:2012jg, Fry:2015rta, Robertson:2016xjh, 2017MNRAS.472.2945R, Banerjee:2019bjp, Nadler:2020ulu, Correa:2022dey, Fischer:2020uxh, Valdarnini:2023dyg, 2026OJAp....957701V, Fischer:2026lwx, Valdarnini:2026cio}. There are alternative algorithms that use a ``deterministic" approach \cite{Huo:2019yhk}. This approach avoids the additional computational cost of deterministic trajectory tracking while retaining the correct statistical scattering rate via the scattering probability. For a pair of simulation particles $i$ and $j$ within the search radius of self-interaction $h_{\rm si}$, the probability of scattering over a time step $\Delta t$ is given by 

\begin{equation}
     P_{ij}=\frac{\sigma_{\rm tot}( v_{\rm rel})}{m}~m_i~v_{\rm rel} ~g_{ij}~\Delta t \, ,
     \label{eq3}
\end{equation}
where $m_i$ is the mass of the simulation particle and $g_{ij}$ is the integral of the overlap of the smoothing kernels of the two particles. The total cross-section is
\begin{equation}
    \frac{\sigma_{\rm tot}( v_{\rm rel})}{m}=\frac{\sigma}{m} +\frac{\sigma^\prime}{m} \Theta(v_{\rm rel}-2v_{\rm th}) \, ,
    \label{eq4}
\end{equation}
where $\sigma/m \equiv \sigma_{\chi\chi \rightarrow \chi\chi}/m_\chi$ and $\sigma^\prime/m \equiv \sigma_{\chi\chi \rightarrow \chi^ \prime \chi ^\prime}/m_\chi$ are the elastic and dissipative scattering cross-sections per unit mass, respectively. For this work, it is assumed that both are isotropic and independent of relative velocity, $v_{\rm rel}$, and $\Theta$ is the Heaviside step function. All simulation particles have the same mass $m_i$. The overlap fraction of the smoothing kernels of two simulation particles is $g_{ij}$, given by 
\begin{equation}
    g_{ij}(r) = \int_0^{ h_{\rm si}} d^3 \textbf{x}' W(|\textbf{x}'|, h_{\rm si})W(|\textbf{x}'+\delta\textbf{x}_{ij}|,{h_{\rm si}}) \, ,
    \label{eq5}
\end{equation}
where $W(r,\rm h)$ is the spline kernel \cite{1985A&A...149..135M}:
\begin{equation}
     W(r,h)=\frac{8}{\pi h^3} \left\{
\begin{array}{ll}
1-6\left(\frac{r}{h}\right)^2 + 6\left(\frac{r}{h}\right)^3\,, &
0\le\frac{r}{h}\le\frac{1}{2} \,,\\
2\left(1-\frac{r}{h}\right)^3 \, , & \frac{1}{2}<\frac{r}{h}\le 1\, ,\\
0 \, , & \frac{r}{h}>1 \, .
\end{array}
\right.
    \label{eq6}
\end{equation}
For every pair of particles within the interaction search radius, we draw a random number, $R$, from a uniform distribution between $0$ and $1$. A scattering event is accepted if $P_{ij}>R$, where the time step, $\Delta t$,  entering the evaluation of $P_{ij}$ is taken to be the smaller of the two particle time steps. Note that $P_{ij}\ll 1$ for our Monte Carlo treatment to be consistent; otherwise, the time step must be reduced \cite{Rocha:2012jg}. 

Once a scattering event is accepted, the post-scattering velocities of the two interacting particles are calculated in their center-of-mass frame. For purely elastic scattering, \raisebox{1pt}{$\chi\chi \rightarrow \chi\chi $}, where $v_{\rm rel}\leq2v_{\rm th}$, the initial and final velocities of the scattering particles ($\vec{v}_i$ and $\vec{v}_f$) have the same magnitude in the center-of-mass frame, but the direction is randomly generated by sampling $\phi$ and $\cos{\theta}$ uniformly in $[0,2\pi]$ and $[0,1]$ respectively\footnote{Since the particles are indistinguishable, $\cos\theta$ can be sampled between $[0,1]$ as opposed to $[-1,1]$.}.  

In the case where $v_{\rm rel}>2v_{\rm th}$, there is a finite probability of having \raisebox{1pt}{$ \chi\chi \rightarrow \chi^\prime \chi^\prime$} interaction. In this kind of interaction, energy is lost, and thus both the magnitude and direction of the final velocities of the interacting particles change. The direction is generated similarly to the elastic case, while the final speed is given as: 
\begin{equation}
    v_f = \begin{cases} 
        v_i & \text{if } v_i \le v_{\rm th} \\ 
        v_i & \mathrm{with\, prob. =} \frac{\sigma}{\sigma+\sigma^\prime}\, \mathrm{if }\, v_i > v_{\rm th}  \\ 
        \sqrt{v_i^2-v_{\rm th}^2} & \mathrm{with \, prob. = } \frac{\sigma^\prime}{\sigma+\sigma^\prime} \,\mathrm{if }\, v_i > v_{\rm th} 
    \end{cases}
    \label{eq7}
\end{equation}
where $v_i$ is the initial speed of one of the particles in the center-of-mass frame (for both particles, the initial speed is the same in the c.o.m. frame as they have identical mass). Note that $\sigma^\prime/m = \cmg{0}$ retains elastic self-interaction. The final speed and direction obtained are assigned to the pair of interacting particles, ensuring conservation of momentum.

We implement the Monte Carlo algorithm for dissipative self-interactions, as described above, by modifying the N-body implementation in the publicly available \textsc{Gadget-2} code \cite{Springel:2005mi}. The native tree-walk of \textsc{Gadget-2} is modified to search for the particle that lies within the search radius $2 h_{\rm si}$ of the target particle $i$. The \textsc{Gadget-2} code uses internal units for mass, length, velocity, and time that differ from the physical units; thus, it must use the appropriate conversion factors \cite{Robertson:2017igt}.
The communication between different processors during gravitational force calculation in \textsc{Gadget-2} is also modified to include velocity communication, which is essential for calculating the scattering probability and obtaining the post-scattering velocity.

Inelastic self-interactions in the dSIDM model introduce a cooling mechanism in addition to heat transfer through elastic self-interactions. Inelastic self-interactions remove kinetic energy from the dark matter halo, thereby accelerating gravothermal core collapse. This means that halo evolution depends not only on gravitational dynamics and the frequency of self-interactions, but also on the rate of energy loss. In the next section (Section \ref{sec:t_diss}), we define characteristic timescales to quantify how these processes influence the evolution of dSIDM halos. Furthermore, we validated our dSIDM implementation by replicating isolated halo simulations across different mass scales, following the setup discussed in \cite{Huo:2019yhk}.

\section{Relevant time scales}
\label{sec:t_diss}
Gravity governs standard halo evolution, but SIDM introduces non-gravitational dynamics that drive thermal and structural changes over time. Evaluating the characteristic timescales of gravity, elastic scattering, and dissipative interactions reveals which mechanism dominates the halo's evolution. In this section, we summarize the different relevant timescales for the constant elastic and dissipative self-interacting cross-section \cite{Essig:2018pzq}. For a more general velocity-dependent cross-section, refer to \cite{Shen:2021frv}, which explores a different dissipative model than in this work.
\\
\\
\textbf{Dynamical time scale:}
The local dynamical time scale at the central region of a typical cluster-mass halo is defined as
\begin{equation}
\label{eq:tdyn}
\begin{aligned}
    t_{\rm dyn} &\equiv \sqrt{\frac{1}{4\pi G\rho}}\\
    &= 0.042\, \mathrm{Gyr} \bigg(\frac{\rho}{10^7\, \mathrm{M_\odot\,/\,kpc^3}}\bigg)^{-1/2} \, ,
\end{aligned}
\end{equation}
where G is the gravitational constant and $\rho$ is the local matter mass density, but in the case of a simulation based solely on dark matter, this quantity is the local dark matter mass density. 
The dynamical timescale characterizes the gravitational response of a halo and is of the order of its local crossing time. Collisionless relaxation through phase mixing or violent relaxation typically occurs over a few $t_{\rm dyn}$.
\\
\\
\textbf{Collision time scale:}
For SIDM, the time scale of scattering or collision becomes relevant. It is a measure of the time over which a dark matter particle is expected to encounter a collision with another dark matter particle. It is given by 
\begin{equation}
    \label{eq:tcoll}
    t_{\rm coll} \equiv \frac{1}{\langle\rho\frac{\sigma_{\rm tot}}{m} v_{\rm rel} \rangle}  \,,
\end{equation}
where $\rho$ is the local dark matter density, $\sigma_{\rm tot}$ is the total constant self-interaction cross-section, and $m$ is the mass of the dark matter particle, $v_{\rm rel}$ is the relative velocity between two interacting dark matter particles, and $\langle...\rangle$ is the average over all possible interactions. We assume that the local velocity distribution of dark matter particles is Maxwell-Boltzmann. Hence, the average over all possible interactions can be treated as a thermal average, yielding (see Appendix \ref{app:tcoll_a} for more details):
\begin{equation}
    t_{\rm coll} = \frac{\sqrt{\pi} }{4 \rho \boldsymbol{\varsigma}_{1\text{D}} \left[ \frac{\sigma}{m} + \frac{\sigma^\prime}{m} \left(1 + \frac{v_{\rm th}^2}{\boldsymbol{\varsigma}_{1\text{D}}^2}\right) e^{-v_{\rm th}^2 / \boldsymbol{\varsigma}_{1\text{D}}^2} \right]},
    \label{eq:tcoll2}
\end{equation}
where $\boldsymbol{\varsigma}_{1\text{D}}$ is the local one-dimensional velocity dispersion of dark matter.
For the central region of a typical cluster-mass halo $\rho$ is of the order $\sim 10^7 \,\mathrm{M_\odot\, kpc^{-3}}$ and the 1D velocity dispersion is of the order of $\sim 1000 \,\rm km/s$. Taking $v_{\rm th} \sim \boldsymbol{\varsigma}_{1\text{D}}$ we obtain:
\begin{equation}
    t_{\rm coll} = 0.206 \, \mathrm{Gyr} \left( \frac{\rho}{10^7 \rm M_{\odot} \, \mathrm{kpc}^{-3}} \right)^{-1} \left( \frac{\boldsymbol{\varsigma}_{1\text{D}}}{1000 \, \mathrm{km/s}} \right)^{-1} \left[ \frac{\sigma}{m} + 0.736\frac{\sigma^\prime}{m}  \right]^{-1}_{\cmg{}}.
\end{equation} 
\\
\\
\textbf{Cooling time scale:}
The cooling (or dissipation) time scale characterizes the time required for an order-unity fraction of the local dark matter kinetic energy to be dissipated through inelastic self-interactions \cite{Shen:2021frv},
\begin{equation}
\label{eq:t_diss}
    t_{\rm diss} = \frac{3}{2} \frac{\rho \boldsymbol{\varsigma}_{1\text{D}}^2}{C},
\end{equation}
where $\rho$ is the local dark matter density, $\boldsymbol{\varsigma}_{1\text{D}}$ is the local 1D velocity dispersion of dark matter, and $ C$ is the effective cooling rate given by
\begin{equation}
\label{eq:C}
    C = \left\langle \rho^2 \frac{\sigma^\prime}{m} v_{\rm rel} \frac{E_{\rm loss}}{m} \right\rangle,
\end{equation}
where $\sigma^\prime/m$ is the inelastic self-interaction cross-section, $v_{\rm rel}$ is the relative velocity of two interacting particles, and $E_{\rm loss}$ is the kinetic energy loss per inelastic collision in the center-of-momentum frame. The thermal average is denoted by $\langle...\rangle$.
Assuming a local Maxwell-Boltzmann velocity distribution, the cooling rate can be evaluated analytically. The resulting expression for the dissipation timescale is (see Appendix \ref{app:tdiss} for details):
\begin{equation}
\label{eq:3.10}
t_{\rm diss} = \frac{3\sqrt{\pi}}{8\rho\boldsymbol{\varsigma}_{1\text{D}} \sigma^\prime/m
}\frac{e^{v_{\rm th}^2 / \boldsymbol{\varsigma}_{1\text{D}}^2}}{ \frac{v_{\rm th}^2}{\boldsymbol{\varsigma}_{1\text{D}}^2}\left(1 + \frac{v_{\rm th}^2}{\boldsymbol{\varsigma}_{1\text{D}}^2}\right)} \,.
\end{equation}
The cooling or dissipative time scale ($t_{\rm diss}$) is inversely proportional to local dark matter density, causing the denser halo center to cool much faster than the halo outskirts. Similarly, a larger inelastic self-interacting cross-section ($\sigma^\prime/m$) increases the cooling rate, leading to an earlier core collapse. The relationship with 1D velocity dispersion ($\boldsymbol{\varsigma}_{1\text{D}}$) is inverse, where a higher dispersion drives more scattering and accelerates collapse. However, the ratio $x = v_{\rm th}/\boldsymbol{\varsigma}_{1\text{D}}$ creates a double-edged effect: for $x\gg1$ it exponentially suppresses total collision counts, while for small $x\ll1$ the energy lost per collision becomes very small, with both extreme limits resulting in extremely slow cooling (the elastic SIDM limit). Optimal cooling and the fastest core collapse occur when $x$ is around $1.27$, where the competing effects of collision frequency and energy loss per collision balance. In a strongly dissipative regime, i.e., $\sigma^\prime/m \gtrsim \cmg{1}$ and $v_{\rm th} \sim \boldsymbol{\varsigma}_{1\text{D}}$, loss of kinetic energy through inelastic self-interactions dominates the thermal evolution of the halo and accelerates core collapse. In this regime, the loss of kinetic energy accelerates gravothermal collapse, making the dissipation timescale an important indicator of the timescale over which the halo's internal structure evolves.

For the central region of a typical cluster-mass halo $\rho$ is of the order $\sim 10^7 \,\mathrm{M_\odot\, kpc^{-3}}$, the 1D velocity dispersion $\boldsymbol{\varsigma}_{1\text{D}}$ is of the order of $\sim 1000 \,\rm km/s$, and $v_{\rm th} \sim \boldsymbol{\varsigma}_{1\text{D}}$ which implies $f(x)\approx 2/e$ we obtain:
\begin{equation}
\begin{aligned}
t_{\rm diss} = 0.42 \, \mathrm{Gyr}  \left( \frac{\rho}{10^7 \mathrm{M_{\odot}} \, \mathrm{kpc}^{-3}} \right)^{-1} \left( \frac{\boldsymbol{\varsigma}_{1\text{D}}}{1000 \, \mathrm{km/s}} \right)^{-1} 
 \left( \frac{\sigma^\prime/m}{\cmg{1}} \right)^{-1} .
\end{aligned}
\end{equation}

The timescale estimates above assume that the local dark matter velocity distribution can be approximated by a Maxwell-Boltzmann distribution characterized by the one-dimensional velocity dispersion, $\boldsymbol{\varsigma}_{1\text{D}}$. Although self-interactions can drive the inner regions of SIDM halos toward thermalization, the velocity distribution need not remain Maxwellian throughout the halo or over its full evolutionary history, particularly in dynamically evolving regions affected by accretion and mergers. The collision and cooling timescales derived above should therefore be regarded as characteristic estimates rather than exact timescales for the evolving halos in our simulations. Similarly, the condition $v_{\rm th}/\boldsymbol{\varsigma}_{1\text{D}}\simeq1.27$ for maximum dissipation follows from the Maxwell-Boltzmann approximation and should be interpreted as an approximate expectation; deviations from a Maxwell-Boltzmann distribution can shift this condition in realistic cosmological halos. More generally, substantial dissipation is expected when $v_{\rm th}$ is of the order of $\boldsymbol{\varsigma}_{1\text{D}}$, such that a significant fraction of particle pairs have relative velocities above the threshold velocity.

The dynamical, collision, and dissipation timescales cover different aspects of the evolution of dark matter halos. The dynamical timescale, $t_{\rm dyn}$, refers to the gravitational response of the halo. The collision timescale, $t_{\rm coll}$, gives the frequency with which dark matter particles interact. The dissipation timescale, $t_{\rm diss}$, measures the rate at which inelastic self-interactions remove kinetic energy, eventually leading to gravothermal core collapse. Although elastic self-interactions primarily redistribute energy within the halo, dissipative interactions provide an additional channel for energy loss, potentially accelerating core collapse. Together, these timescales provide a framework for understanding the different physical processes governing the evolution of dSIDM halos and the role of dissipative interactions in accelerating gravothermal collapse.

Before exploring large-volume cosmological N-body simulations for dSIDM models, it is important to test the code on simple cases and compare its results with existing literature. We performed N-body simulations with isolated NFW halos \cite{Navarro:1995iw} identical to \cite{Huo:2019yhk}. As mentioned earlier, their collision criterion was ``deterministic", while ours is ``probabilistic". 
Three halos ranging from dwarf to cluster masses are simulated with eSIDM and dissipative SIDM (dSIDM). For the cluster-scale halo, \cite{Huo:2019yhk} reported the development of a steeper density profile than the initial NFW profile at $t \simeq 1.7 \,\mathrm{Gyr}$, while our simulation yields a comparable time of $t \simeq 1.5 \,\mathrm{Gyr}$. For the Milky Way-scale halo, we find excellent agreement, with both studies at $t \simeq 1.9\,\mathrm{Gyr}$. In contrast, a significant discrepancy is observed for the dwarf-scale halo. Although \cite{Huo:2019yhk} reported collapse at $t \simeq 7\,\mathrm{Gyr}$, our simulations indicate the formation of a steep central cusp at $t \simeq 1.5\,\mathrm{Gyr}$. Since the cluster and Milky Way results were reproduced successfully, the origin of this discrepancy appears to be specific to the dwarf-halo regime and warrants further investigation (see the Appendix \ref{NFW_a}). 

After validating our dSIDM implementation, we can now extend our investigation to large-volume cosmological simulations. This allows us to investigate the effects of dissipative self-interactions in more realistic structure formation and cosmological environments. In the next section (Section \ref{Simulation}), we describe the cosmological simulation setup, including the initial conditions, numerical parameters, and simulation methodology.
\section{Overview of large-volume cosmological simulation}
\label{Simulation}
We perform cosmological simulations of different dark matter models using the publicly available cosmological N-body/SPH code \textsc{Gadget-2} \cite{Springel:2005mi}. The initial conditions are generated using the N-GENIC code at redshift $z=99$. The cosmology adopted in these simulations is $\Lambda$CDM with $\Omega_m=0.314$, $\Omega_\Lambda=0.686$, $\Omega_b=0.03$, Hubble parameter $h=0.71$, $n_s=1.0$, $\sigma_8=0.9$. The simulations use a box size of $1\,\mathrm{Gpc}/h$ with $1024^3$ dark matter particles, corresponding to a particle mass of approximately $m_{\rm p}\approx\Msun{8.12\times10^{10}}$. The $1\,\mathrm{Gpc}/h$ box provides a sufficiently large population of cluster-mass halos, for example $M_{\rm vir}\sim\Msun{1\mbox{-}2\times10^{14}}$, enabling us to statistically investigate their properties through stacked density and velocity-dispersion profiles, splashback features, and related observables. The gravitational force softening length is set to approximately $1/40$ of the mean inter-particle separation, corresponding to $\Mpc{0.025}$. These simulations were run from $z=99$ to $z=0$. We use the $z=0$ snapshot for most of our analysis on halo properties, and the snapshot at $z=0.48$ is used for comparison with the weak lensing measurements (more on this in Section \ref{sec: Weaklensing}). We use the publicly available halo finder code \textsc{Rockstar} \cite{2013ApJ...762..109B} to identify halos. Halo catalogs are constructed by imposing a minimum threshold of $100$ particles per halo in the \textsc{Rockstar} configuration. This corresponds to a minimum reliably resolved halo mass of approximately $M_{\rm min}\approx\Msun{8.12\times10^{12}}$. Consequently, only halos above this resolution threshold were included in the HMF analysis. The evolution of central density with redshift $z$ is done using the merger tree code \textsc{Consistent Trees} \cite{2013ApJ...763...18B}, which required a large number of snapshots. For this purpose, we took 150 snapshots, non-uniformly distributed between $z=10$ and $z=0$, with more snapshots at lower redshifts. The model for dSIDM has three parameters: $\sigma/m$, $\sigma^\prime/m$, and $v_{\rm th}$. These parameters should be chosen carefully to achieve physically relevant results. Table \ref{table:1} gives a summary of the different parameter values chosen for the dark matter model in this work. 
The general form of the shorthand is given as $\mbox{e}_{\sigma/m}$ for elastic SIDM and $\dSIDM{\sigma/m}{\sigma^\prime/m}{v_{\rm th}}$ for dissipative SIDM. We include CDM and $\rm e_1$ simulations as reference cases for comparison with established results in the literature, together with the dSIDM models introduced in this work.

As discussed earlier (Section \ref{sec:t_diss}), the choice of $v_{\rm th}$ is such that it is of the order of the local 1D velocity dispersion to achieve a large dissipative effect. Therefore, for cluster-mass scale analysis, values from a wide range of $100$ to $2000 \,\mathrm{km/s}$ are taken for $v_{\rm th}$ with constant $\sigma/m=\sigma^\prime/m=\cmg{1}$. This ensures that we can explore dissipative regimes from mild to strong, as well as the elastic limit. The interplay between elastic and inelastic scattering and their effects on structure can be investigated by keeping $v_{\rm th}= 1000 \,\mathrm{km/s}$ and varying $\sigma/m$ and $\sigma^\prime/m$. We also consider models with a modest inelastic cross-section and a lower threshold velocity, $\dSIDM{1}{0.2}{600}$ and $\dSIDM{1}{0.2}{100}$, motivated by the requirement of efficient dissipation in lower-mass halos. 

The code has been tested in the extreme elastic limits of dSIDM with $\sigma^\prime/m=\cmg{0}$ ($\dSIDM{1}{0}{1000}$), with $v_{\rm th}$ very large ($\dSIDM{1}{1}{50000}$), and with $v_{\rm th}=0 \, \mathrm{km/s}$ ($\dSIDM{1}{1}{0}$). All three simulations reproduced the expected behavior of eSIDM halos, producing a constant-density thermalized core.

\begin{table}[htbp]
\centering
\begin{tabular}{l|c|c|c}
\hline
\textbf{Name} & $\boldsymbol{\sigma/m[\rm {cm}^2/{g}]}$ & $\boldsymbol{\sigma^\prime/m[\rm cm^2/g]}$ & $\boldsymbol{v_{\rm th}[\rm km/s]}$ \\
\hline

CDM   & -- & -- & -- \\
$\rm e_1$  & 1 & -- & -- \\
$\dSIDM{1}{0.2}{100}$ & 1 & 0.2 & 100 \\
$\dSIDM{1}{1}{100}$ & 1 & 1 & 100 \\
$\dSIDM{1}{0.2}{600}$ & 1 & 0.2 & 600 \\
$\dSIDM{1}{1}{600}$ & 1 & 1 & 600 \\
$\dSIDM{0}{1}{1000}$ & 0 & 1 & 1000 \\
$\dSIDM{1}{1}{1000}$ & 1 & 1 & 1000 \\
$\dSIDM{2}{1}{1000}$ & 2 & 1 & 1000 \\
$\dSIDM{1}{2}{1000}$ & 1 & 2 & 1000 \\
$\dSIDM{2}{2}{1000}$ & 2 & 2 & 1000 \\
$\dSIDM{1}{1}{1300}$ & 1 & 1 & 1300 \\
$\dSIDM{1}{1}{1500}$ & 1 & 1 & 1500 \\
$\dSIDM{1}{1}{1700}$ & 1 & 1 & 1700 \\
$\dSIDM{1}{1}{2000}$ & 1 & 1 & 2000 \\
\hline
\end{tabular}
\caption{Dark matter models and their corresponding interaction parameters. CDM stands for cold dark matter; $\rm e_1$ denotes eSIDM with constant $\sigma/m=\cmg{1}$; the rest are dSIDMs have shorthand of $\dSIDM{\sigma/m}{\sigma^\prime/m}{v_{\rm th}}$. Values for the threshold velocity were selected to explore the elastic limit, mild, and, finally, the strong dissipative regime with $\sigma/m=\sigma^\prime/m=\cmg{1}$ for cluster-mass halos. Interplay between $\sigma/m$ and $\sigma^\prime/m$ for the same $v_{\rm th} =1000 \, \mathrm{km/s}$ has also been explored along with mild dissipation models such as $\dSIDM{1}{0.2}{100}$ and $\dSIDM{1}{0.2}{600}$.}
\label{table:1}
\end{table}
\section{Results}
\label{sec:Result} 
Here we present the results of the cosmological N-body simulation of dSIDM for the $1$ Gpc$/h$ box with $1024^3$ particles. We study the impact of dark matter dissipation on halo properties by using, firstly, individual massive halos in the box. This well-resolved structure allows us to reliably probe the innermost regions, where we expect core collapse to occur in strong dSIDM scenarios. We also examine the overall power spectrum, which describes the clustering of matter across scales (see the Appendix \ref{sec: Power spectrum}). The Halo Mass Function for each dark matter model, which probes halo abundances across different mass scales. These provide additional insights into the effects of dissipative self-interactions on halo structure and the formation of cosmic structure. Finally, we present stacked profiles of cluster-mass halos within a mass range of $\Msun{1\mbox{-}2 \times 10^{14}}$. The stacked profiles of density and velocity provide important insights into how collective effects of dissipative interactions modify the radial distribution of dark matter and the dynamical state of halos.

\subsection{Individual massive halo}
\label{sec: Most massive halo}
\begin{figure}[t]
	\centering
        \includegraphics[width=\textwidth]{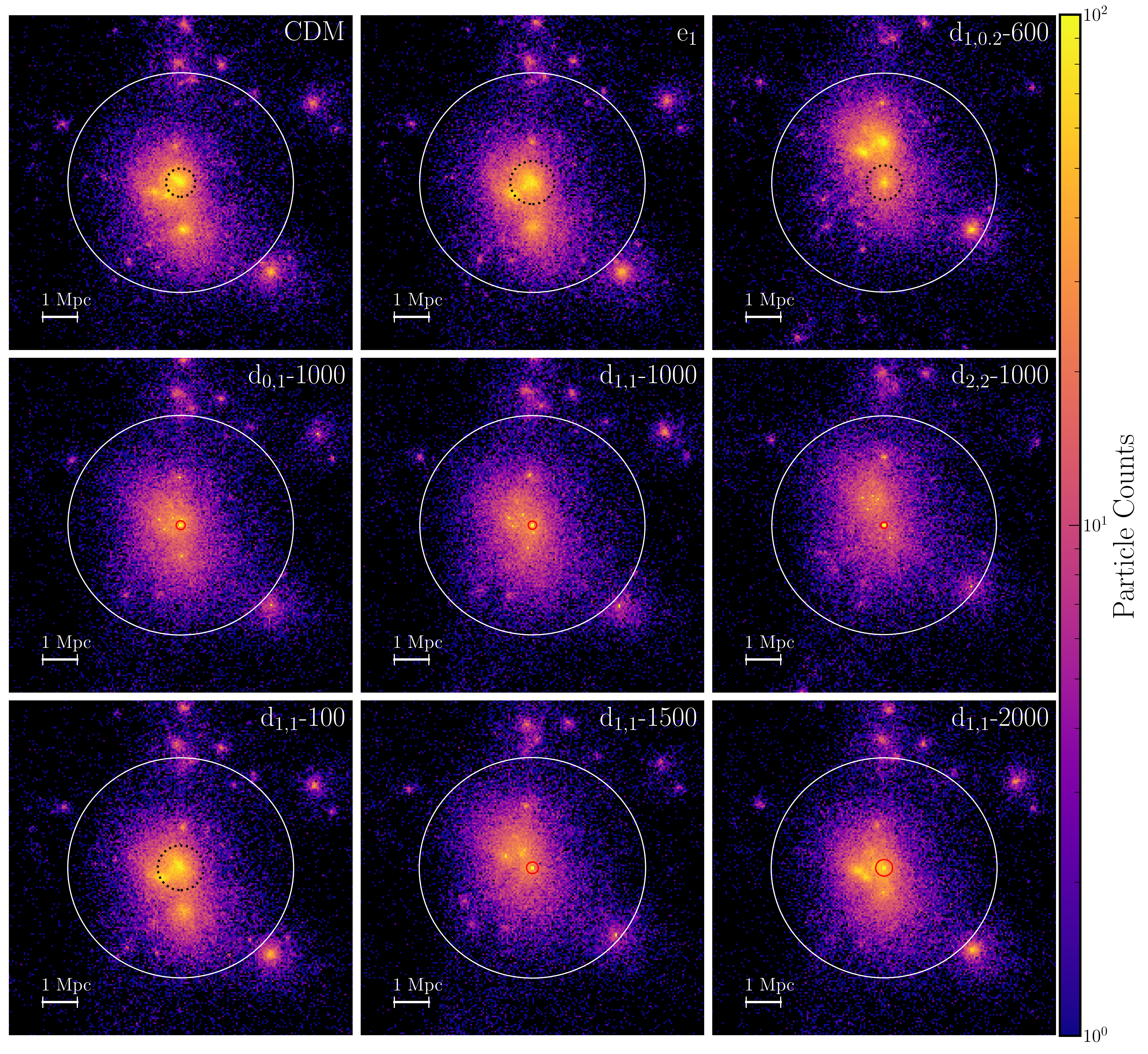}

	\caption{Most massive halo in the simulation box for different DM models. The image shows a 2D projection of the dark matter halo along the $z$-axis, on the same color stretch. The white circle represents $R_{\rm vir}$ of the corresponding halo, the black dotted circle represents $R_{\rm core}=10\times R_{0.1\%}$, and the red circle represents $100\times R_{\rm core}$, where $R_{0.1\%}$ is the radius of the sphere that encloses $0.1\%$ of the virial mass of the halo. Models with a visible black circle indicate that the most massive halo has not core-collapsed. The larger the black circle, the puffier the halo, indicating elastic self-interaction. Models with a red circle indicate that the most massive halo has a collapsed core.}
	\label{fig:2}
\end{figure}

We begin by examining the properties of individual massive halos in our simulations, which contain sufficient particles to resolve the effects of self-interactions on halo structure. The most massive halo in the CDM simulation box has a virial mass of $\Msun{4.2\times10^{15}}$ and a virial radius $R_{\rm vir}=\Mpc{3.27}$. The total number of particles within $R_{\rm vir}$ is approximately $\sim 5\times 10^4$. The most massive halos in the $\rm e_1$ and dSIDM simulations have comparable virial masses, all within $5\%$ of the virial mass in CDM and with similar virial radii. Figure \ref{fig:2} shows the projected density map of the most massive halo in each simulation. As can be seen, the most massive halo in each simulation corresponds to the same physical system, although their centers may be slightly displaced in some models. The large number of particles within the virial radius (shown by the white solid circle) of these most massive halos provides sufficient resolution to study how different self-interaction models affect an individual halo's properties. 

We first investigate how elastic and inelastic self-interactions modify the spatial distribution of matter within the most massive halo and its surrounding environment. The two-dimensional projected density maps in Figure \ref{fig:2} are constructed by projecting particles within $\Mpc{4.5}$ of the halo center along the $z$-axis of the simulation box. The resulting density maps use the same color scale across all models to facilitate a direct comparison. In Figure \ref{fig:2}, the white circle represents $R_{\rm vir}$ of the corresponding halo, the black circle represents $R_{\rm core}=10\times R_{0.1\%}$, and the red circle represents $100\times R_{\rm core}$, where $R_{0.1\%}$ is the radius of the sphere that encloses $0.1\%$ of the virial mass of the halo \cite{Shen:2021frv}.

In this figure, the first two panels in the top row correspond to CDM and ${\rm e}_1$ (elastic scattering with $\sigma/m=\cmg{1}$). These comparisons have been extensively studied in the literature \citep{Rocha:2012jg, Peter:2012jh, Banerjee:2019bjp}, and our overall results are consistent with previous work. We see the ``coring'' of the density in the center of the halo in ${\rm e}_1$ as opposed to the concentrated cusp in CDM (the core radius is indicated by the black dashed circles in both figures). Additionally, in the case of CDM, the most massive halo and its surrounding subhalos are well-defined and largely in an elliptical configuration as opposed to the more diffuse (puffy) and rounder distribution in ${\rm e}_1$ \cite{Rocha:2012jg, Peter:2012jh, Banerjee:2019bjp}. 

In the case of dissipative models, we expect that increasing $\sigma^\prime/m$ enhances inelastic scattering, thus triggering core collapse earlier and increasing the central density. For the most massive halo, $v_{\rm th} =1000$ and $1500 \, \mathrm{km/s}$ are expected to exhibit more efficient dissipation for the adopted cross-sections, as their threshold velocities $v_{\rm th}$ would be comparable to their local one-dimensional velocity dispersion $\boldsymbol{\varsigma}_{1\text{D}}$ of dark matter particles in the most massive halo, corresponding to maximum cooling efficiency (see Section \ref{sec:t_diss}). As expected from the enhanced dissipation, the models in the middle row and the bottom-middle panel of Figure \ref{fig:2} exhibit a core collapse. The core collapse produces a more compact spatial distribution of the host and subhalos compared to the CDM and $\rm e_1$ halos. $R_{\rm core}$ becomes sufficiently small that we plot $100R_{\rm core}$ (red circle), which is still smaller than the corresponding core scales in CDM and $\rm e_1$. The collapsed cores appear as bright, compact structures (such as the one inside the red circle) surrounded by a relatively underdense region. The matter from the region that is now underdense was transferred toward the core by both gravitational contraction and dissipative cooling. In the case of $\dSIDM{1}{1}{2000}$ (bottom row, right plot), the dissipative effects are less prominent but still visible. A dSIDM with small $\sigma^\prime/m$, as in the case of $\dSIDM{1}{0.2}{600}$ (top right), is less diffused compared to $\rm e_1$, due to the dissipative effect. While $\dSIDM{1}{1}{100}$ (bottom left) is in the elastic limit for the most massive halo and is identical to $\rm e_1$.

\begin{figure}[t]
    \centering
    \includegraphics[width=\linewidth]{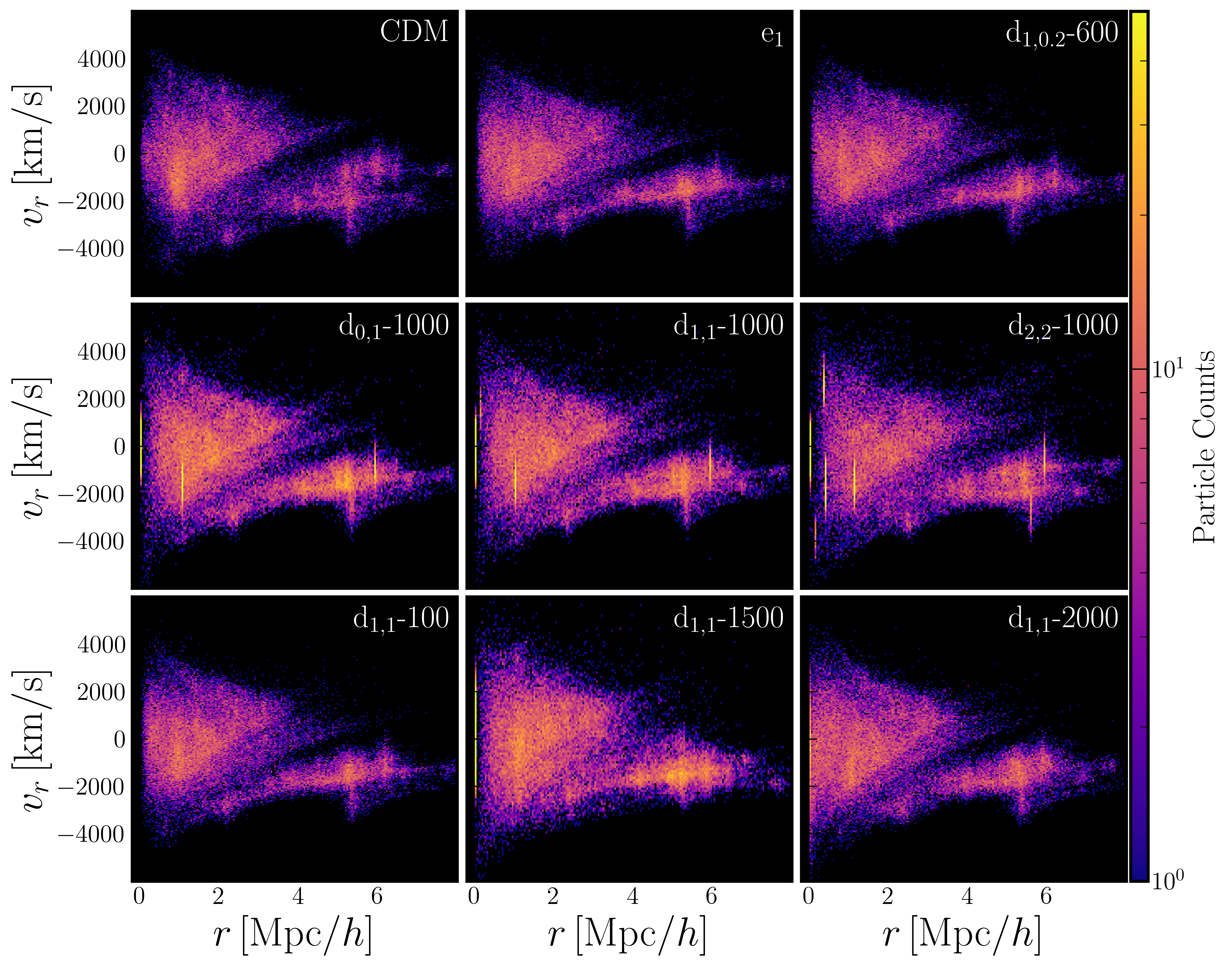}
    \caption{Phase space plot of radial velocity and radial distance from the center of the second most massive halo. Narrow, bright vertical features are visible in dSIDM models in the middle row and the bottom-middle panel, indicating core-collapse not only of the host halo but also of the surrounding subhalos. Dissipative SIDM models with no such features lie in the elastic limit of the model.}
    \label{fig:3}
\end{figure}

Having examined the spatial distribution of the most massive halo, we next investigate its internal phase-space structure to understand how elastic and inelastic self-interactions modify the particle kinematics and infall patterns. We examine the radial phase-space distribution, $v_r$ versus $r$, where $r$ is the distance from the halo center and $v_r$ is the radial component of each particle's velocity relative to the halo center-of-mass velocity. In Figure \ref{fig:3}, we have shown $v_r$ versus $r$ for the second most massive halo, with a virial mass of $\Msun{2.8\times10^{15}}$, in the CDM simulation box and the corresponding matched halos from all other simulations. We use this halo instead of the most massive one because the latter is not yet fully relaxed, which complicates the interpretation of its phase-space structure. All panels use the same color scale, with brighter regions indicating a higher particle number density in phase space. The infalling region of the CDM halo (top left panel) shows two clearly visible infalling streams around $r$ between $6$ and $\Mpc{8}$, at different velocities due to an anisotropic CDM halo similar to that reported in \cite{Banerjee:2019bjp}. In the infalling stream of the CDM halo, a faint vertical feature at $r\sim \Mpc{5.5}$ corresponds to a subhalo. For $\rm e_1$ (top middle panel) and $\dSIDM{1}{1}{100}$ (elastic limit; bottom left panel), there is only one infalling stream, which implies a more isotropic halo. Introducing mild dissipation, $\dSIDM{1}{0.2}{600}$ (top right panel), has a phase-space distribution similar to that of $\rm e_1$. However, for $\dSIDM{1}{1}{2000}$ (bottom right panel), a larger velocity dispersion is visible in the innermost regions, consistent with the effects of inelastic scattering. Decreasing $v_{\rm th}$, as in the case of $\dSIDM{1}{1}{1500}$ (bottom middle panel), $\dSIDM{1}{1}{1000}$, $\dSIDM{0}{1}{1000}$ and $\dSIDM{2}{2}{1000}$ (middle row panels), results in a narrow bright vertical feature at $r \sim \Mpc{10^{-3}}$ (also see Figure \ref{fig:4} in Appendix \ref{app: logPhaseSpace}). We identified this feature as the core-collapse region, where a large number of particles are concentrated within a small radial extent and exhibit a large radial velocity distribution. The feature is approximately symmetric about $v_r=0$, indicating a compact and dynamically hot collapsed core rather than a coherent radial inflow. This feature appears to be detached from the rest of the distribution. This indicates redistribution of dark matter from the surrounding regions towards the center during core collapse, producing a compact central structure and leaving a relatively underdense region in the intermediate region between the collapsed core and the outer halo. The subhalos in the host halo environment undergo core collapse too (bright vertical features in the infalling and multi-streaming regions). In addition, $\dSIDM{2}{2}{1000}$ (middle right panel) has two visible infalling streams, similar to CDM, indicating a triaxial halo.

\begin{figure}[t]
    \centering
    \includegraphics[width=0.7\textwidth]{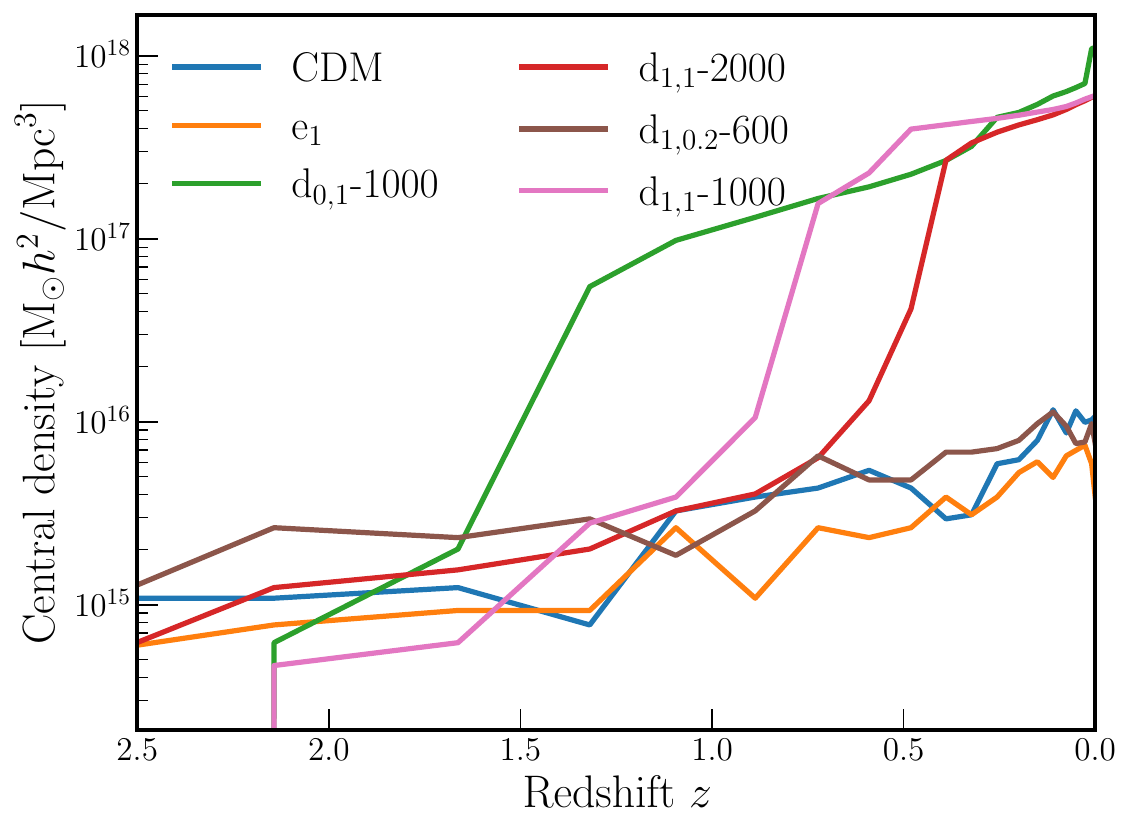}
    \caption{Evolution of central density with redshift. Central density is defined as the comoving density within $50\, \mathrm{kpc}/h$ comoving distance from the center of the halo. Dissipative models exhibit a clear core collapse phase except for $\dSIDM{1}{0.2}{600}$.}
    \label{fig:central_density}
\end{figure}

To investigate the onset and progression of core collapse, we examine the time evolution of the central density of the most massive halo in various dark matter models. The merger tree code \textsc{Consistent Trees} \cite{2013ApJ...763...18B} is used to track the evolution of the most massive halo from the CDM simulation and its corresponding matched halos from a few selected self-interacting dark matter models. The comoving density within a comoving distance of $50\, \mathrm{kpc}/h$ from the center of the halo is plotted against the redshift $z$. In Figure \ref{fig:central_density}, all models show an increase in central density over time, although the central density growth rate differs significantly between models. In the $\rm e_1$ model, elastic self-interactions lead to core formation, resulting in a central density that remains below the CDM value over most of the evolution. The $\dSIDM{1}{0.2}{600}$ model initially develops a central density higher than that of CDM. However, its subsequent density growth is suppressed, indicating that elastic scattering counteracts further central contraction. In contrast, models with larger inelastic cross-sections $\sigma^\prime/m$ exhibit a rapid increase in central density, characteristic of gravothermal core collapse. Interestingly, the $\dSIDM{0}{1}{1000}$ halo core collapses earlier than the other dSIDM with non-zero $\sigma/m$, which means that the elastic self-interaction cross-section delays the core collapse. Increasing the threshold velocity also delays core collapse, as demonstrated by the later collapse of the $\dSIDM{1}{1}{2000}$ model compared to models with lower threshold velocities.

The analysis of individual massive halos demonstrates that dissipative self-interactions can significantly alter their internal structure and evolution. However, an important question is whether these effects also extend to the overall distribution of matter and the halo population. To investigate this, we examine the matter power spectrum (see Appendix \ref{sec: Power spectrum}) and the halo mass function across the different dark matter models.
\subsection{Halo mass function}
\label{sec: HMF}
As a fundamental probe of cosmic structure formation, the halo mass function (HMF) tracks the comoving number density of dark matter halos across mass scales. Because this abundance directly maps the non-linear evolution of matter perturbations, the HMF serves as a sensitive diagnostic for distinguishing standard CDM from alternative scenarios like eSIDM and dSIDM.

We identified halos in $z=0$ snapshots using the \textsc{Rockstar} halo finder~\cite{2013ApJ...762..109B}. \textsc{Rockstar} employs a six-dimensional friends-of-friends (6D FoF) phase-space algorithm that utilizes both positional and velocity information of particles to identify gravitationally bound structures. We considered only distinct host halos; subhalos were excluded. Halo masses were defined using the virial mass $M_{\rm vir}$ reported by Rockstar after the unbinding procedure. We also examined the mass including unbound particles ($M_{\rm all}$) and found qualitatively similar trends. Therefore, in this work, we present only the bound virial masses.

\begin{figure}[t]
    \centering
    \includegraphics[width=\textwidth]{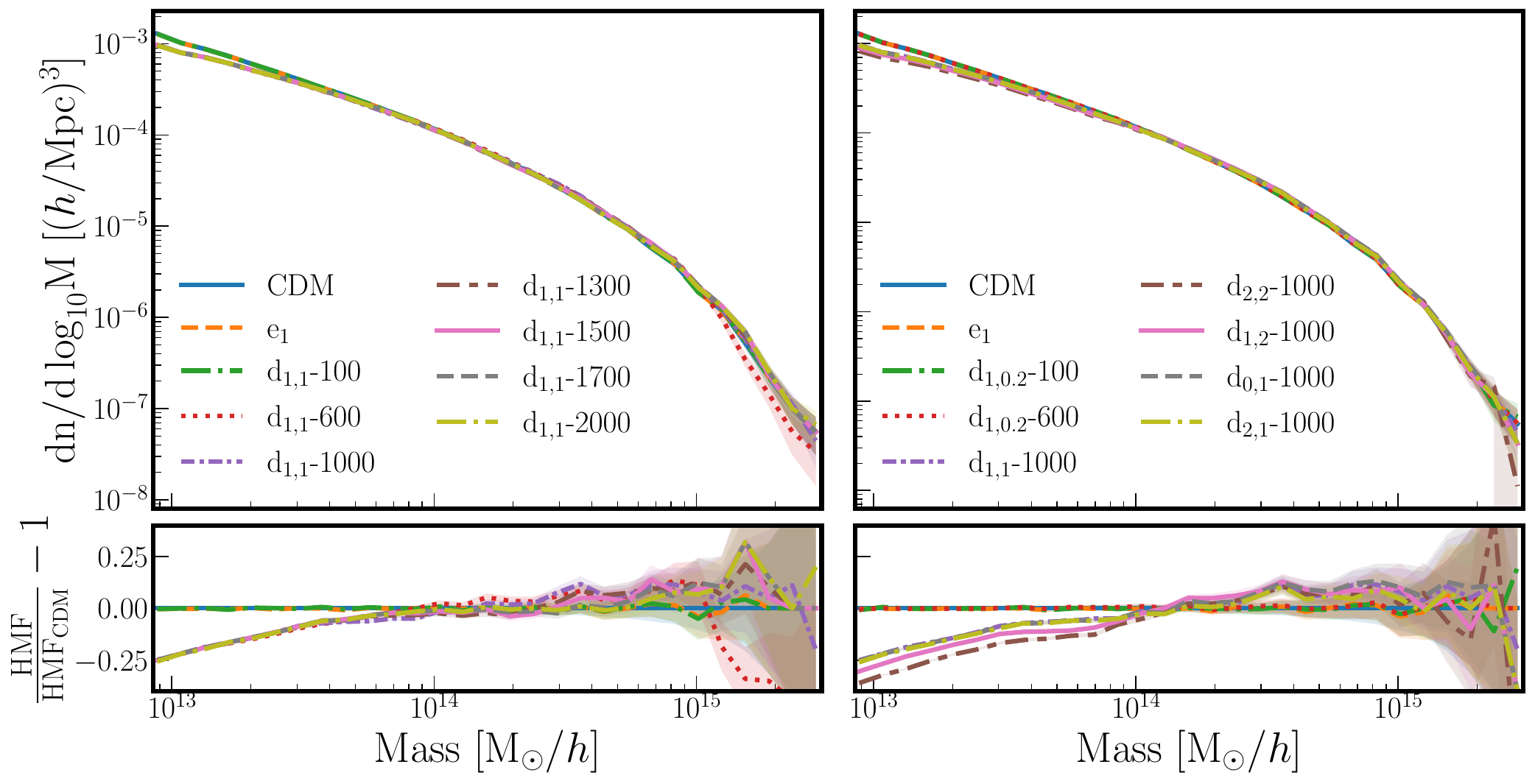}
    \caption{Halo Mass Function of various dark matter models. CDM (blue) and $\rm e_1$ (orange) are on both the left and right panels for reference, while the top-left panel shows dSIDM varying $v_{\rm th}$ between $100$ and $2000 \, \mathrm{km/s}$ with constant $\sigma/m=\sigma^\prime/m=\cmg{1}$.The bottom left panel shows the relative deviation of the HMF of the dark matter model shown in the top-left panel from that of CDM. This panel shows as large as $25\%$ suppression in HMF for dSIDMs with strong dissipation for the masses $M_{\rm vir}< \Msun{10^{14}}$. This suppression is independent of $v_{\rm th}$. There is also surge in HMF for masses $M_{\rm vir} > \Msun{10^{14}}$. The top right panel shows dSIDM with various combinations of $\sigma/m$ and $\sigma^\prime/m$ with constant $v_{\rm th}=1000 \, \mathrm{km/s}$. The panel also shows $\dSIDM{1}{0.2}{600}$ and $\dSIDM{1}{0.2}{100}$, which correspond to mild dissipation and the elastic limit for cluster-mass halos, respectively. Similar to the bottom left panel, the bottom right panel has relative suppression in the HMF of dSIDM models for halo masses $M_{\rm vir}< \Msun{10^{14}}$ and a surge in HMF for $M_{\rm vir} > \Msun{10^{14}}$. This suppression is independent of a change in $v_{\rm th}$ for a given value of $\sigma/m$ and $\sigma^\prime/m$, but increases with an increase in $\sigma^\prime/m$. The mild and elastic limit of dSIDM follows the CDM curve. The shaded regions indicate the $1\sigma$ Poisson error bands.}
    \label{fig:HMF}
\end{figure}

The halo mass function was computed by binning halos in logarithmic mass intervals and evaluating the comoving number density in each bin,
\begin{equation}
\mathrm{HMF}=\frac{\mathrm{d}n}{\mathrm{d}\log_{10}M}=\frac{N_{\rm halo}}{V\, \Delta \log_{10}M}\,,
\label{eq:HMF}
\end{equation}
where $N_{\rm halo}$ is the number of halos in a mass bin of width $\Delta \log_{10}M$, and $V$ is the comoving volume of the simulation box. The shaded regions shown in Figure \ref{fig:HMF} correspond to Poisson uncertainties associated with halo counts in each bin. 

Compared to CDM, the total number of \textsc{Rockstar} halos (including subhalos) drops by roughly $1\%$ for $\rm e_1$, $\dSIDM{1}{0.2}{600}$, $\dSIDM{1}{0.2}{100}$, and $\dSIDM{1}{1}{100}$, and by $14$–$17.5\%$ for the remaining dSIDM models. When considering only distinct host halos, the reduction is much smaller: about $0.1\%$ for $\rm e_1$, $\dSIDM{1}{0.2}{100}$, and $\dSIDM{1}{1}{100}$, $0.03\%$ for $\dSIDM{1}{0.2}{600}$, and $12$–$15\%$ for the remaining dissipative models. Therefore, we should expect significant deviations in the HMF of strong dissipative SIDM models from that of the CDM.

Figure \ref{fig:HMF} shows a suppression in the abundance of dSIDM halos, relative to both CDM and $\rm e_1$, for $M_{\rm vir}<\Msun{10^{14}}$, with the exception of $\dSIDM{1}{0.2}{600}$, $\dSIDM{1}{0.2}{100}$, and $\dSIDM{1}{1}{100}$. At higher masses, $M_{\rm vir}>\Msun{10^{14}}$, the HMF exhibits an enhancement compared to CDM and $\rm e_1$. The left panels show that suppression at lower masses is largely independent of the threshold velocity $v_{\rm th}$, whereas enhancement at higher masses varies among dissipative models. The right panels further show that the suppression becomes more pronounced as the inelastic cross-section, $\sigma^\prime/m$, increases. In contrast, the mildly dissipative models and those that are effectively in the elastic limit closely follow the CDM HMF.

To gain insight into the origin of the suppressed halo abundance, we performed a halo-by-halo matching analysis for CDM, $\rm e_1$, and $\dSIDM{1}{1}{1000}$ for a representative mass interval of $10^{13}\le M_{\rm vir}/(\Msun{})\le2.5\times10^{13}$ for CDM halos. We find more than $99.5\%$ of CDM halos in the mass range mentioned above to have identifiable $\rm e_1$ counterparts, while this number is $98.5\%$ for $\dSIDM{1}{1}{1000}$. This high matching fraction indicates that the suppression in the HMF is not primarily due to the disappearance of halos, but rather to changes in their assigned virial masses. The small fraction of unmatched objects may instead reflect differences in how \textsc{Rockstar} identifies and classifies structures, rather than the physical disappearance of halos. Approximately $80\%$ of the matched $\dSIDM{1}{1}{1000}$ halos exhibit smaller virial masses than their CDM counterparts, with a median mass shift of $\sim -10\%$. However, only $50.5\%$ of the $\rm e_1$ halos had smaller virial masses, with a median mass shift of $\sim -0.4\%$. Consequently, a substantial fraction of halos migrate into lower-mass bins, providing a natural explanation for the local suppression of the halo mass function in this mass range. 

Although the higher mass bin of $M_{\rm vir}>\Msun{10^{14}}$ shows a gain in HMF for dSIDM models compared to CDM and $\rm e_1$. CDM and $\rm e_1$ have about $1.3\%$ fewer halos in this mass bin. Approximately $80\%$ of the matched $\dSIDM{1}{1}{1000}$ halos have larger virial masses than their CDM counterparts, with a median mass shift of approximately $3\%$. In comparison, only $48\%$ of the matched $\rm e_1$ halos show an increase in virial mass, with a negligible median mass shift. This redistribution of halos towards higher virial masses can contribute to the observed enhancement at the high-mass end of the HMF. The enhancement in the high-mass end of the HMF is also accompanied by a boost in the matter power spectrum around $k\approx2\,h/\mathrm{Mpc}$ (see Figure \ref{fig:power} in Appendix \ref{sec: Power spectrum}). This enhancement in matter clustering is consistent with the increased abundance of cluster-mass halos observed in the HMF. Further investigation to infer a physical explanation for such mass migration in dSIDMs may require exploring the evolutionary history of these halos, which we will defer to future work. 

The introduction of inelastic self-interactions significantly modifies the halo abundance across different mass scales and enhances matter clustering on small scales. Our analysis of individual massive halos has also revealed substantial changes in their internal structure relative to CDM. Next, we investigate whether these modifications are also reflected in the average properties of halos by stacking cluster-scale halos and examining their density and velocity dispersion profiles (Section \ref{sec: Stacking cluster}). 
\subsection{Cluster-Scale Halo Structure} 
\label{sec: Stacking cluster}
Stacking cluster-mass halos enables a statistical study of halos by canceling out noise from the low resolution of our simulations at these mass scales. It also provides a direct connection to observables, since cluster populations can be statistically characterized through quantities such as weak-lensing measurements and other probes of their mass distribution. The mass range of $\Msun{1\mbox{-}2\times 10^{14}}$, which is the mass of the dark matter cluster halos, is considered for this purpose. This mass range shows a similar halo abundance across all simulations, which corresponds to approximately the same number of halos in each model. Each of our simulation boxes, with a length of $1 \,\mathrm{Gpc}/h$, contains approximately $24,000$ halos in the aforementioned mass range. This provides a sufficiently large sample for statistically robust measurements of their stacked properties. 
\\
\\
\textbf{Density \& Velocity profile}
\\
\\
The density and velocity dispersion profiles for CDM and eSIDM have been extensively studied in the context of zoom-in or isolated-halo simulations, as well as in cosmological simulations, where they are presented as stacked profiles in the literature \cite{Banerjee:2019bjp}. In the case of dSIDM, to the best of our knowledge, only isolated halo or semi-numerical fluid models have been studied. For cosmological simulations, we will compare the stacked density and velocity dispersion profiles of cluster-mass halos in CDM and eSIDM with those in the existing literature and follow the same prescription to obtain stacked density and velocity dispersion profiles for our dSIDM simulations.

\begin{figure}[t]
	\centering
		\includegraphics[width=\textwidth]{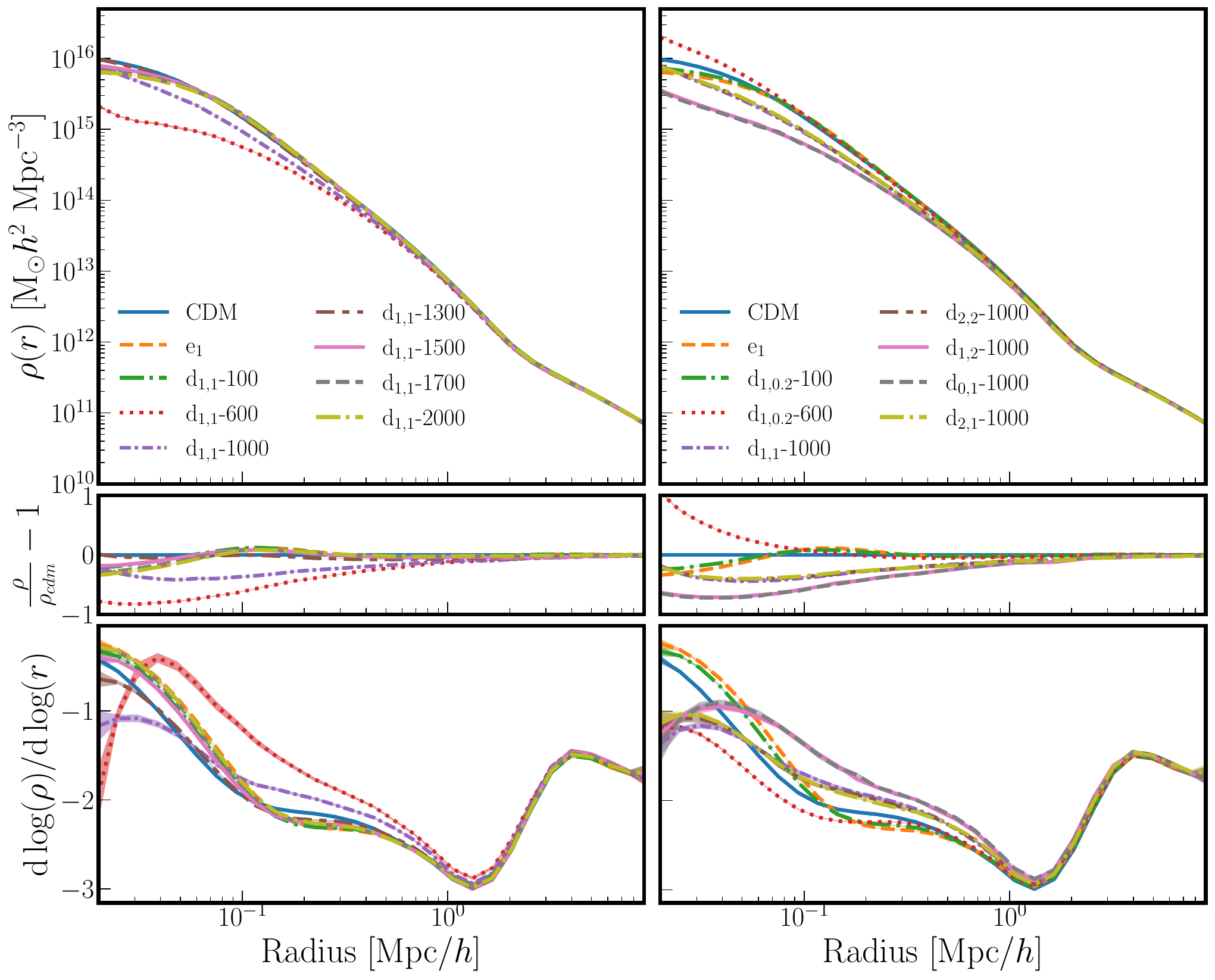}
		\caption{Top: Stacked density profile of cluster-mass halos in the mass range of $\Msun{1\mbox{-}2 \times 10^{14}}$. The average scale radius of stacked halos is $\Mpc{0.178}$. CDM (blue) has the NFW profile; $\rm e_1$ (orange) forms the core. The left panel has dSIDM with constant $\sigma/m=\sigma^\prime/m=\cmg{1}$ and varying $v_{\rm th}$ from $100 \, \mathrm{km/s}$ to $2000\, \mathrm{km/s}$. The right panel has $\dSIDM{1}{0.2}{100}$, $\dSIDM{1}{0.2}{600}$ and dSIDM with constant $v_{\rm th}=1000\, \mathrm{km/s}$ and varying $\sigma/m$ and $\sigma^\prime/m$. Middle: Relative change in stacked density profile of dark matter model relative to that of CDM. The top and middle panels show $\rm e_1$ and dSIDM models in the elastic limit of this mass bin, showing suppression in the inner region and forming a core, while strong dissipative models have a suppressed density at intermediate scales ($\Mpc{0.04<r<0.18}$), implying that mass transfer to smaller scales results in a steeper density profile than CDM. Bottom: Splashback feature for various dark matter models. While there is no significant change in the splashback feature's position, it is somewhat shallower for strongly dissipative SIDM. The shaded regions indicate the $1\sigma$ standard error of the mean.}
		\label{fig:5}
\end{figure}

Figure \ref{fig:5} shows the stacked density profile, the relative change in the stacked density profile of the dark matter model with respect to CDM, and the logarithmic slope of the stacked density profile, ${\rm d}\log \rho / {\rm d}\log r$. At large scales, the stacked density profile (top panels in Figure \ref{fig:5}) shows that all dark matter models are very similar, as expected, since self-interactions are prevalent in the highly dense inner regions of halos. However, towards the halo center, their profiles begin to differ. The CDM stacked density profile continues to increase, whereas the $\rm e_1$ profile becomes approximately constant, indicating the formation of a central core. Due to the lack of resolution on very small scales ($r/r_s < 0.1$ or $r < \Mpc{0.018}$), these stacked profiles are unreliable. Nevertheless, we can still identify a qualitative trend. 

In the upper-left panel of Figure \ref{fig:5}, keeping $\sigma/m=\sigma^\prime/m=\cmg{1}$ fixed, we observe that decreasing $v_{\rm th}$ from $2000$ to $600\,\mathrm{km/s}$ causes the stacked density profile to evolve from closely following the $\rm e_1$ profile to a progressively steeper profile. It first approaches the CDM profile and then becomes increasingly cuspy, eventually developing a core-collapsed central region. This evolution involves a redistribution of dark matter from intermediate radii towards the center, resulting in a shallower density profile on intermediate scales ($\sim 0.2 r_s<r< r_s$; $\Mpc{0.04}<r<\Mpc{0.18}$) and accompanied by a highly dense central region ($< 0.1 r_s$ or $\Mpc{0.018}$). This is further confirmed by the middle left panel of Figure \ref{fig:5}, which shows a large density suppression of approximately $25\%$ to $35\%$ on a scale of approximately $r \sim \Mpc{0.2}$ for $\dSIDM{1}{1}{1000}$ and even greater for $\dSIDM{1}{1}{600}$. The strength of this redistribution depends on $v_{\rm th}$ through its ratio to the one-dimensional velocity dispersion ($\boldsymbol{\varsigma}_{1\text{D}}$) of the halo (Eq. \ref{eq:3.10}). The strongest effects occur when $v_{\rm th}$ is comparable to $\boldsymbol{\varsigma}_{1\text{D}}$, which corresponds to the maximum cooling efficiency. 

Further changes in $v_{\rm th}$ on either side of $\boldsymbol{\varsigma}_{1\text{D}}$ would produce weaker dissipation, approaching the elastic limit. Thus, reducing $v_{\rm th}$ to $100\, \mathrm{km/s}$ results in a behavior similar to $\rm e_1$, since dissipative effects become negligible due to the low cooling efficiency when $v_{\rm th}/\boldsymbol{\varsigma}_{1\text{D}}$ is small.
The $\rm e_1$ and dSIDMs in the elastic limit for cluster-mass halos ($\dSIDM{1}{1}{100}$, $\dSIDM{1}{1}{1500}$, $\dSIDM{1}{1}{1700}$, and $\dSIDM{1}{1}{2000}$) have a small suppression on scales $\Mpc{r<0.07}$ indicating the formation of the core with a bump on scale $r \sim \Mpc{0.1}$ associated with the transfer of dark matter particles from the inner regions.

In the upper and middle right panels of Figure \ref{fig:5}, $v_{\rm th }$ is kept constant at $1000\, \mathrm{km/s}$, and the effects of various combinations of $\sigma/m$ and $\sigma^\prime/m$ on the density profile have been inferred. We expect an increase in the inelastic cross-section, $\sigma^\prime/m$, to produce a steeper inner density profile. Increasing the inelastic scattering cross-section $\sigma^\prime/m$ leads to a shallower density profile at intermediate scales. This implies that on very small scales ($r/r_s < 0.1 \,\text{or} \,r<\Mpc{0.018}$) the halo has a larger density, indicating core collapse. Thus, dSIDMs with $\sigma^\prime/m=\cmg{2}$ form a denser central region compared to dSIDMs with $\sigma^\prime/m=\cmg{1}$. The mild dSIDM model $\dSIDM{1}{0.2}{600}$ does not have suppression in the stacked density profile but has a steeper profile than CDM. Although the elastic-limit dSIDM model $\dSIDM{1}{0.2}{100}$ has features similar to $\rm e_1$.
	
We also look at the boundary regions of dark matter halos. The splashback radius, $ R_{\rm sp}$, is defined as the radius at which accreted matter reaches the apocenter of its first orbit after infalling into the halo \citep{Diemer:2014xya, Adhikari:2014lna, More:2015ufa}. It is the physical boundary of the halo, separating the multi-stream region of collapsed matter from the infalling region. The splashback radius is characterized by a steepening in the density profile of the halo, which can be observed as a sharp drop in the logarithmic slope of the density profile, ${\rm d}\log \rho / {\rm d}\log r$.
To identify the splashback radius in our simulations, we analyze the radial density profiles of dark matter halos and compute the logarithmic slope, ${\rm d}\log \rho / {\rm d}\log r$, where $\rho(r)$ is the density obtained after subtracting the background density. The splashback radius is located at the minimum of this slope, beyond which the density profile rises again to the background level. The shallower splashback feature indicates that the boundary is diffused. In the bottom panels of Figure \ref{fig:5} shows ${\rm d}\log \rho / {\rm d}\log r$ vs $r$. The minima lie at exactly the same radius in all models, but their magnitudes differ. Again, strong dSIDMs have a shallower splashback feature than CDM, whereas mild ones more or less coincide with CDM minima. 
Furthermore, to investigate the effects of inelastic self-interaction along the halo formation history, we split the cluster-mass halo population into two groups based on their accretion rates. The accretion rate serves as a proxy for the recent assembly history of halos: earlier-forming halos generally have lower recent accretion rates, while more recently formed halos tend to accrete more rapidly. We find that earlier-forming halos exhibit cuspier density profiles, indicating more pronounced core collapse, compared to recently formed halos (see Appendix \ref{app:accretion}). This means that the halos that formed earlier underwent a longer phase of dissipative cooling and hence have more pronounced core collapse. 

\begin{figure}[t]
		\centering
		\includegraphics[width=\textwidth]{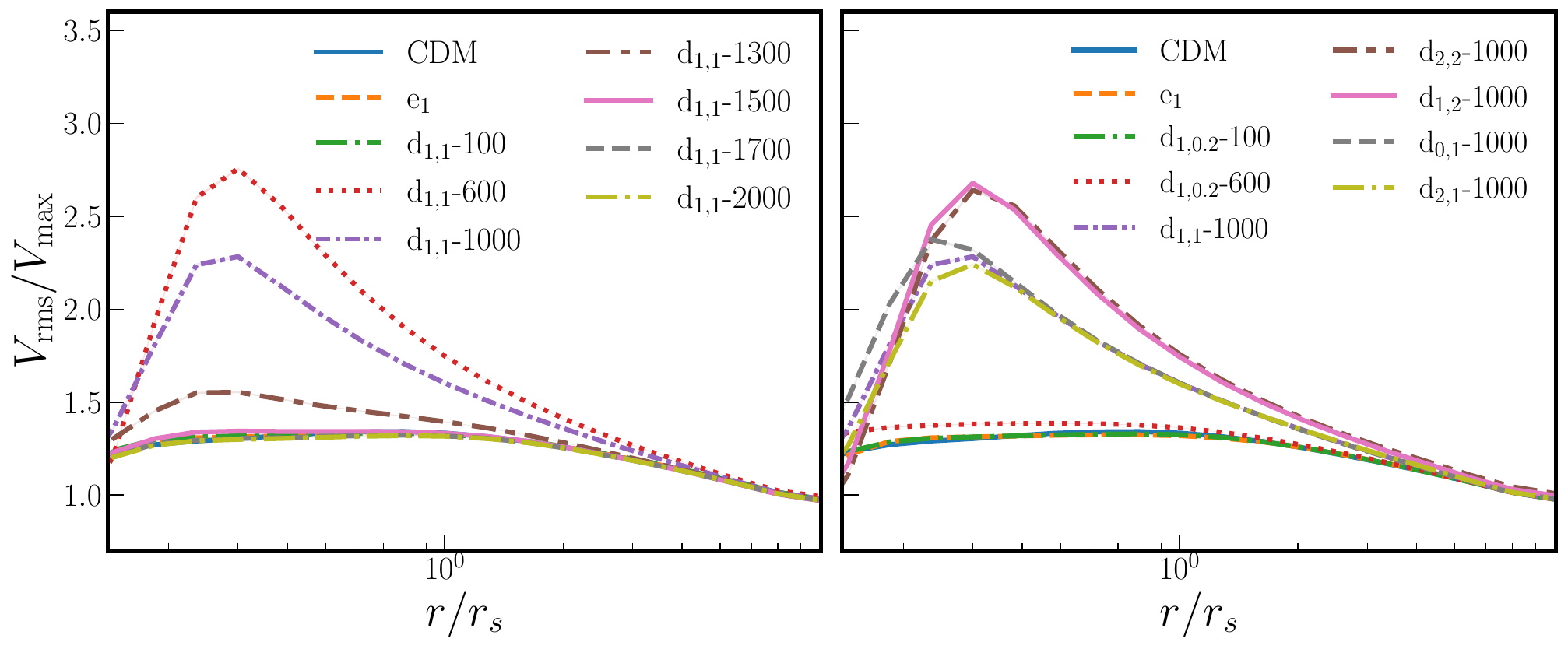}
		\caption{Stacked velocity dispersion profile of cluster-mass halos of mass $\Msun{1\mbox{-}2 \times 10^{14}}$. The mean scale radius and the mean maximum circular velocity of the stacked halos are $\Mpc{0.178}$ and $843.3\, \mathrm{km/s}$, respectively. CDM (blue) has a cold inner region, and $\rm e_1$ (orange) is thermalized, thus having a constant velocity dispersion in the inner region. The left panel has dSIDM with constant $\sigma/m=\sigma^\prime/m=\cmg{1}$ and varying $v_{\rm th}$ from $100 \, \mathrm{km/s}$ to $2000\, \mathrm{km/s}$. The right panel has $\dSIDM{1}{0.2}{100}$, $\dSIDM{1}{0.2}{600}$ and dSIDM with constant $v_{\rm th}=1000$km/s and varying $\sigma/m$ and $\sigma^\prime/m$. For strong dSIDMs, velocity dispersion is large compared to CDM and $\rm e_1$ as expected. The shaded regions indicate the $1\sigma$ standard error of the mean.}
		\label{fig:6}
\end{figure}

Figure \ref{fig:6} shows the stacked root-mean-square (rms) velocity dispersion profiles of CDM, $\rm e_1$, and the different dSIDM models. In the left panel, keeping $\sigma/m=\sigma^\prime/m=\cmg{1}$ fixed, we find that decreasing $v_{\rm th}$ from $2000$ to $600\,\mathrm{km/s}$ increases the stacked velocity dispersion. This increase is consistent with the core-collapsed structure produced by dissipative scatterings. The higher velocity dispersion in the central regions is a characteristic feature of the temperature increase during core collapse. The right panel of Figure \ref{fig:6} shows that increasing $\sigma^\prime/m$ leads to a higher stacked velocity dispersion compared to CDM, as expected. We also find that increasing $\sigma/m$ slightly reduces the velocity dispersion at intermediate radii ($\Mpc{0.04}<r<\Mpc{0.18}$). This trend is evident when comparing the profiles of $\dSIDM{1}{2}{1000}$ and $\dSIDM{2}{2}{1000}$, with the former exhibiting a slightly higher velocity dispersion than the latter.

To further support this interpretation, we also examined the enclosed mass profiles (see Appendix \ref{app:mass_enc}). The strongly dissipative models exhibit a significant enhancement in the enclosed mass at small radii compared to the CDM model, while the profiles gradually converge at larger radii. This confirms that the suppression of density at intermediate radii is accompanied by a concentration of mass towards the center, consistent with gravothermal collapse. We also looked at the effects of dissipative self-interactions on the shape of the halos in the mass range of $\Msun{1\mbox{-}2 \times 10^{14}}$ (see Appendix \ref{app: Shape of halos}).

\section{Dark Matter Models against Weak Lensing Observations}
\label{sec: Weaklensing}
In the previous section, we presented the stacked 3D mass density profile of the cluster-mass halos in the mass range $\Msun{1\mbox{-}2 \times 10^{14}}$. Here, we extend this analysis to the projected two-dimensional mass distribution of these halos, which can be directly related to observables from weak-lensing surveys. Large-scale weak lensing surveys, such as the Dark Energy Survey (DES) \cite{DES:2005dhi}, the Hyper Suprime-Cam (HSC) survey \cite{Miyazaki:2002wa, 2018PASJ...70S...1M}, and the upcoming LSST \cite{LSSTScience:2009jmu}, provide measurements that can be compared with the corresponding weak lensing signal predicted from simulations. This, in principle, helps in constraining the properties of dark matter, including its self-interaction cross-section and dissipative nature. The key observable in weak lensing studies is excess surface mass density ($\Delta \Sigma(R)$), which is directly related to the measured tangential shear estimated from the ellipticity measurements of observed background galaxies \cite{DES:2021qzb, Adhikari:2024aff}. $\Delta \Sigma$ is defined as the difference between the mean surface mass density within a projected radius $R$ ($\bar{\Sigma}(<R)$) in the sky of the cluster and the surface mass density at $R$ ($\Sigma(R)$). The excess surface mass density is given by
\begin{equation}
\label{eq:DeltaSigma}
\Delta \Sigma(R) = \bar{\Sigma}(<R) - \Sigma(R) \,.
\end{equation}
To compare our simulations with weak-lensing observations and investigate the constraints on dSIDM, we follow the analysis presented in \cite{DES:2021qzb, Adhikari:2024aff}. In \cite{Adhikari:2024aff}, the weak lensing measurement of galaxies from the Dark Energy Survey around clusters from the Atacama Cosmology Telescope Survey\footnote{https://act.princeton.edu/} was employed to constrain the parameters for elastic and dissipative SIDM. However, their analysis of dSIDM relied on semi-analytical fluid simulations, whereas we use cosmological N-body simulations

Tangential shear was measured between distances of $\Mpc{0.2}$ and $\Mpc{30}$ from the center of the cluster in 15 bins, which are logarithmically spaced. The crowding of the Galaxy near the cluster centers introduces additional uncertainty in the measurements. Consequently, the measurements below $\Mpc{0.2}$ are excluded from the analysis. For further details, see \cite{DES:2021qzb}.

To compare the simulated dark matter models with observations, we construct halo samples with mass representative of those in the observational sample. The \textsc{Rockstar} halo finder is used to create a halo catalog from simulation snapshots. Using this catalog, a lower bound of halo mass is chosen for the cluster-mass halos, such that they match the mean mass of the galaxy clusters from the observations, $\overline{M_{500c}}=2.72 \times \Msun{10^{14}} $. Where $\overline{M_{500c}}$ is the mass within the radius that encloses the average density exactly 500 times the critical density of the universe, $R_{500c}$. Although the observations are in a redshift range of $0.15<z<0.7$, a snapshot corresponding to the average redshift of $\bar{z}=0.48$ is used in this work.

The projected 2D mass density profiles are obtained from a simulation snapshot by binning particles in coaxial cylindrical shells around the halo. These cylindrical shells are then projected along the symmetry axis that passes through the halo center and is aligned with the line of sight.
The excess surface density for each halo is obtained from Eq. \ref{eq:DeltaSigma}. We calculate the enclosed surface density, $\bar{\Sigma}(<R)$, by summing the masses of all particles within the projected radii from the center of the halo $R_i < R$ and dividing by the area $\pi R^2$. The surface density at $R$, $\Sigma(R)$, is estimated from the mass contained in a narrow projected cylindrical annulus extending from $R - \mathrm{d}R$ to $R + \mathrm{d}R$, with $\mathrm{d}R = 10\,\mathrm{kpc}/h$. The mass in this annulus is divided by its area to yield $\Sigma(R)$. We obtained stacked $\Delta \Sigma(R)$ by taking the average of the excess surface density profile of each halo.

\begin{figure}[t]
    \centering
    \includegraphics[width=0.7\linewidth]{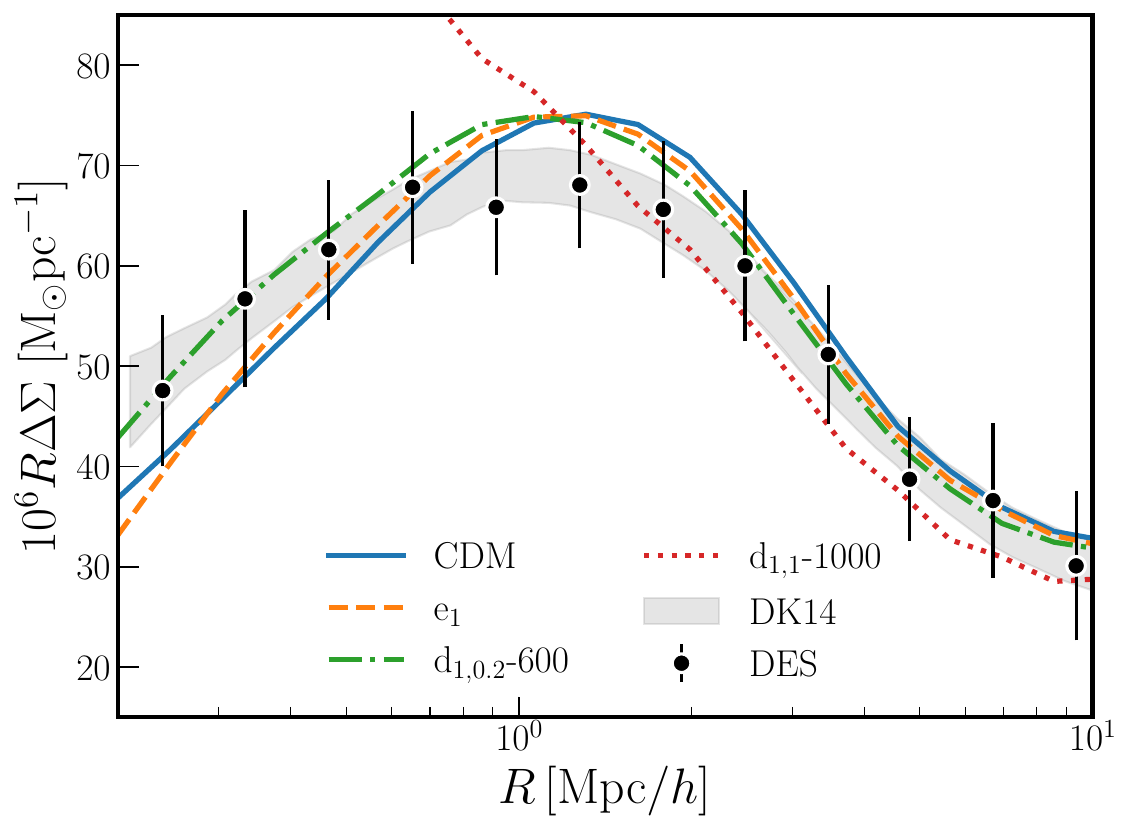}
    \caption{Stacked R$\Delta \Sigma$ profile from various dark matter models at $z\sim0.48$ and compared with the weak-lensing data obtained from DES. Data are fitted with the DK14 profile indicated by the $1\sigma$ band (grey). Clearly, strong dissipative models are ruled out. CDM, $\rm e_1$, mostly fits the measurements. But $\rm e_1$ misses data in the inner region of the halo. The best fit comes from a mild dissipative regime, $\dSIDM{1}{0.2}{600}$, for cluster-mass halos.}
    \label{fig:10}
\end{figure}

Figure \ref{fig:10} shows the excess surface density ($R\Delta \Sigma$) as a function of the comoving projected radius $R$. The points, along with error bars, denote the measurements. The gray-shaded region represents the $1\sigma$ distribution of the fitted parameters obtained via MCMC, using the DK14 (Diemer \& Kravtsov) \cite{Diemer:2014xya} dark matter density profile to fit the weak lensing measurements.

Our results for CDM and $\rm e_1$ are mostly within error bars, except deep inside the region for $\rm e_1$, around the $\sim \Mpc{0.3}$ distance from the center. In the region $\Mpc{0.4}<R<\Mpc{1}$, $\rm e_1$ has a larger stacked $R\Delta \Sigma(R)$, which we attribute to the outward redistribution of dark matter during core formation due to self-interactions. The CDM and $\rm e_1$ curves in the inner region, $R<\Mpc{0.4}$, have very different shapes compared to the measured signal; all measured data points are above the simulation predictions. This discrepancy was also observed by both \cite{DES:2021qzb, Adhikari:2024aff}. In the case of $\dSIDM{1}{1}{1000}$, the stacked $R\Delta \Sigma(R)$ profile is within error bars of the measured data in the outskirts and diverges from the data points in the inner regions.  

Dissipative self-interactions transfer mass from intermediate radii toward the halo center, producing a steeper inner 3D density profile. Since $\Delta\Sigma(R)$ depends on the difference between the enclosed mean surface density and the local surface density, it is particularly sensitive to mass accumulation in central regions. Consequently, the increased central mass leads to a larger $\Delta\Sigma$ signal even if $\Sigma(R)$ is suppressed at intermediate radii, as seen in the case of dSIDM with strong dissipation. This explains the huge deviation of the stacked $R\Delta\Sigma$ profile of $\dSIDM{1}{1}{1000}$ compared to the measurements at scales $R\leq\Mpc{1}$.

A viable dark matter model must remain consistent with observations across different halo mass scales. In the cluster-mass regime considered here, we verified that increasing $\sigma^\prime/m$ leads to a greater deviation from the observed weak-lensing signal, particularly at small projected radii. Furthermore, if sufficient dissipation is required to induce core collapse in dwarf-mass halos, a lower $v_{\rm th}$ is needed to account for their smaller velocity dispersions. We therefore include the $\dSIDM{1}{0.2}{600}$ model to examine whether such a scenario is also consistent with cluster-scale weak-lensing observations. Among all dark matter simulations, including CDM, eSIDM, and dSIDMs, $\dSIDM{1}{0.2}{600}$ shows the closest agreement with the weak lensing observations. A dSIDM model with smaller $v_{\rm th}$, namely $\dSIDM{1}{1}{100}$, was checked against the observations (although not shown here). As they lie in the elastic limit of the dSIDM model for cluster-mass halos, they follow $\rm e_1$ at almost all scales, as expected. 

In \cite{Adhikari:2024aff}, the $\dSIDM{1}{1}{600}$ model was found to provide the best fit to weak lensing measurements among the dSIDM models considered, using semi-analytical fluid simulations. However, halo-environment effects, accretion, and hierarchical structure formation can be incorporated in cosmological N-body simulations. These effects indeed significantly influence the evolution of the dSIDM halo.
With improvements in weak-lensing measurements from current/future surveys such as LSST \cite{LSSTScience:2009jmu} and Euclid \cite{laureijs2011eucliddefinitionstudyreport}, the error bars in Figure \ref{fig:10} will shrink. This will allow us to put stringent constraints on dark matter self-interaction.   
\section{Summary and Discussion}
\label{sec: con}
We presented the first-ever large-box cosmological simulations of dissipative Self-Interacting Dark Matter (dSIDM). These large-volume simulations automatically incorporate cosmic environmental effects, mergers, and accretion. The dissipative component in dSIDM removes kinetic energy from dark matter halos through inelastic scatterings, modifying their gravothermal evolution and driving them toward core collapse on cosmological timescales. We studied its effects across a range of observables, including the matter power spectrum, the halo mass function, density profiles, velocity dispersion profiles, and the excess surface density profile $\Delta\Sigma$. The key findings of our work are as follows :
 \begin{itemize}
     \item Inelastic self-interactions accelerate the gravothermal core collapse of dark matter halos, with the strength of dissipation increasing with the inelastic cross-section $\sigma^\prime/m$. The efficiency of dissipation also depends on the threshold velocity ($v_{\rm th}$) relative to the characteristic velocity dispersion of the halo ($\boldsymbol{\varsigma}_{1\text{D}}$). In general, substantial dissipation is expected when $v_{\rm th}$ is of the order of the local one-dimensional velocity dispersion, $\boldsymbol{\varsigma}_{1\text{D}}$. For a Maxwell-Boltzmann velocity distribution, analytical results give maximum dissipation at $v_{\rm th}/\boldsymbol{\varsigma}_{1\text{D}}\simeq 1.27$; therefore, this precise value depends on the assumed velocity distribution. When $v_{\rm th}\gg\boldsymbol{\varsigma}_{1\text{D}}$, only a small fraction of the pair of particles have a relative velocity that exceeds the threshold velocity, resulting in inefficient energy loss. In contrast, when $v_{\rm th}\ll\boldsymbol{\varsigma}_{1\text{D}}$, although inelastic scattering becomes more frequent, the energy loss per collision is smaller, again reducing the overall dissipation. Thus, the dissipative effects weaken as the threshold velocity moves sufficiently far from the characteristic velocity dispersion of the dark matter halo, approaching the elastic SIDM limit in the high-threshold regime.
     \item We observed suppression in lower mass bins ($ < \Msun{10^{14}}$) of the Halo Mass Function (HMF), and enhancement in higher mass bins ($\geq \Msun{10^{14}}$). The suppression was identical for all dissipative models with constant $\sigma^\prime/m$ and varying $v_{\rm th}$. Increasing $\sigma^\prime/m$ with constant $v_{\rm th}$ produces larger suppression. Through a halo-by-halo matching analysis, we found that this suppression is not caused by the complete disappearance or disruption of halos; instead, the reduction in abundance is due to the matched dSIDM halos having smaller virial masses than their CDM counterparts. This causes a large fraction of halos to shift into lower mass bins, which explains the local suppression observed in the halo mass function. An enhancement in the HMF at higher mass scales is consistent with the boost in the power spectrum $P(k)$ on scales of $\Mpc{3}$ ($k\gtrsim2 \,h/\mathrm{Mpc}$) and smaller. This effect depends strictly on the parameters that control the cooling rate, the inelastic self-interaction cross-section ($\sigma^\prime/m$) and the threshold velocity ($v_{\rm th}$), and is independent of the elastic self-interaction cross-section $\sigma/m$.
     \item Investigation of the most massive objects reveals that core collapse occurred not only in the host halo but also in the subhalos surrounding the host halo. Stacking cluster-mass halos revealed that dSIDM halos have a denser density profile, higher velocity dispersion, and more mass enclosed in their innermost regions compared to CDM halos. These signatures are consistent with accelerated gravothermal evolution and core collapse.
     \item Our results show that dissipative effects are more prominent than expected from isolated halo simulations. Our full cosmological box N-body simulation incorporates all cosmic environmental effects, accretion, and mergers.  These effects disrupt the halo's inner profiles and, coupled with inelastic scattering, produce greater dissipation.
     \item The recent accretion history of halos influences the strength of dissipative evolution. Splitting the cluster-mass halo population according to their recent accretion rates, we find that earlier-forming halos, which generally have lower recent accretion rates, exhibit cuspier density profiles and more pronounced core collapse than more recently formed halos.
     \item The weak lensing measurement of galaxies from the Dark Energy Survey around clusters from the Atacama Cosmology Telescope Survey was used to constrain parameters for both elastic and dissipative SIDM. We constructed a $R\Delta\Sigma$ profile by stacking halos selected to match the observation's mean mass and mean redshift. The CDM curve barely fits within the error bars in the innermost region, while $\rm e_1$ and dSIDMs at the elastic limit for this mass range miss the innermost error bar, which is consistent with the literature \cite{DES:2021qzb, Adhikari:2024aff}. These measurements also rule out a large portion of the parameter space of dSIDM models with strong dissipation. The dSIDM model with mild dissipation ($\dSIDM{1}{0.2}{600}$) is in good agreement with weak lensing measurements. This implies that mild dissipation remains a viable candidate and suggests that current and upcoming weak-lensing surveys may provide a powerful avenue for constraining dissipative dark matter interactions. In particular, measurements of halo density profiles and lensing signals can probe aspects of dark matter microphysics.
 \end{itemize}
In the future, it will be interesting to investigate which among the halo environment, accretion, and mergers has a more prominent effect on the evolution of the dSIDM halo. This problem can be tackled using multiple techniques. Constrained initial condition simulations can provide testbeds for varying accretion rates in a controlled manner. Zoom-in simulations on various mass scales could provide a deeper understanding of the effects of dissipation at small scales. This will enable constraining the dSIDM parameter space across all mass scales. As discussed in this work, the dSIDM model with mild dissipation (such as $\dSIDM{1}{0.2}{600}$) most closely matches measurements from weak lensing of galaxy clusters. These models are expected to consistently form core-collapse halos with a smaller average velocity dispersion, as in the case of group, Milky Way, or dwarf-mass-scale halos. Future studies combining cosmological/zoom-in simulations with observational probes such as weak lensing, galaxy kinematics, and cluster density profiles will enable robust constraints on dissipative dark matter models over the entire parameter range. It is worth noting that these simulations were dark matter-only; including baryons and feedback processes in hydrodynamical simulations would provide a deeper understanding of possible degeneracies and enable robust constraints on the nature of dark matter interactions.
The framework developed in this work, demonstrating the distinct and potentially observable imprints of dissipative SIDM models, provides a foundation for such investigations.

\acknowledgments
The authors thank Basudeb Dasgupta and James Gurian for helpful discussions. YK thanks Siddhant Sen, Vikhyat Sharma, and Eishica Chand for discussions and feedback. YK acknowledges financial support from the University Grants Commission (UGC), India, through the UGC–SRF fellowship. The authors acknowledge the National Supercomputing Mission (NSM) for providing computing resources
of ‘PARAM Brahma’ at IISER Pune, which is implemented by C-DAC and supported by the
Ministry of Electronics and Information Technology (MeitY) and Department of Science and
Technology (DST), Government of India. YK also acknowledges the Infosys Foundation Travel Award (IISER-P/InfyFnd/Trv/402) for providing travel support to present this research. SA was supported under ANRF grant SRG/2023/001563.
% Bibliography
\appendix
\section{Time Scale}
\subsection{Collision time scale}
\label{app:tcoll_a}
To derive Eq. \ref{eq:tcoll2}, we assume that the local velocity distribution of dark matter particles is Maxwell-Boltzmann. Hence, the average over all possible interactions can be treated as a thermal average:
\begin{equation}
    \langle X\rangle = \frac{1}{2\sqrt{\pi}\boldsymbol{\varsigma}^3_{1\text{D}}}\int^\infty_0 dv_{\rm rel}v_{\rm rel}^2e^{-v_{\rm rel}^2/4\boldsymbol{\varsigma}^2_{1\text{D}}}X \, ,
\end{equation}
where $\boldsymbol{\varsigma}_{1\text{D}}$ is the local one-dimensional velocity dispersion of dark matter. Following Eq. \ref{eq4}, the collision time scale for dSIDM will be given by:
\begin{equation}
    t_{\rm coll}^{-1} = \frac{\rho}{2\sqrt{\pi} \boldsymbol{\varsigma}^3_{1\text{D}}} \left[\frac {\sigma}{m} \int_{0}^{2v_{\rm th}} dv_{\rm rel} \, v_{\rm rel}^3\, e^{-v_{\rm rel}^2/4\boldsymbol{\varsigma}^2_{1\text{D}}}\, + \bigg(\frac{\sigma}{m} + \frac{\sigma^\prime}{m}\bigg) \int_{2v_{\rm th}}^{\infty} dv_{\rm rel} \, v_{\rm rel}^3\, e^{-v_{\rm rel}^2/4\boldsymbol{\varsigma}^2_{1\text{D}}} \right].
\end{equation}

Further solving yields a simplified version, Eq. \ref{eq:tcoll2}, which implies that $t_{\rm coll}$ is smaller at higher density and higher velocity dispersion, thus leading to more self-interactions. The collision time scale $t_{\rm coll}$ has a complicated relationship with the self-interaction cross-section. For $\sigma^\prime/m =0$ or $v_{\rm th}\gg\boldsymbol{\varsigma}_{1\text{D}}$, we recover the expression for pure elastic self-interacting dark matter. If $v_{\rm th}\ll\boldsymbol{\varsigma}_{1\text{D}}$, then almost all particles can undergo inelastic scattering; the effective cross section would be $\sigma_{\rm eff}/m\sim \sigma/m +\sigma^\prime/m$, corresponding to the minimum $t_{\rm coll}$ and the more frequent collisions. Although the energy loss per collision will be very small, Eq. \ref{eq7}, which tends to the pure-elastic SIDM case. Another interesting scenario is when $v_{\rm th}\sim \boldsymbol{\varsigma}_{1\text{D}}$, then $\sigma_{\rm eff}/m\sim \sigma/m +0.736\sigma^\prime/m$, which indicates that only a fraction of collisions dissipate energy.
\subsection{Collapse time scale}
\label{app:tdiss}
For the dSIDM model considered here, $E_{\rm loss}=mv^2_{\rm th}$, and following the same procedure as the one for the collision time scale in section \ref{sec:t_diss} and section \ref{app:tcoll_a}, then Eq. \ref{eq:C} becomes:
\begin{equation}
C = \frac{\rho^2}{2\sqrt{\pi}\boldsymbol{\varsigma}^3_{1\text{D}}} \frac{\sigma^\prime}{m} v_{\rm th}^2 \int_{2v_{\rm th}}^{\infty} dv_{\rm rel}\, v_{\rm rel}^3 \, e^{-v_{\rm rel}^2/4\boldsymbol{\varsigma}_{1\text{D}}^2}.
\label{eq:c_v}
\end{equation}
Solving and substituting Eq. \ref{eq:c_v} in Eq. \ref{eq:t_diss} gives:
\begin{equation}
\label{eq:3.10_a}
t_{\rm diss} = \frac{3\sqrt{\pi}}{8\rho\boldsymbol{\varsigma}_{1\text{D}} \sigma^\prime/m
}\frac{e^{v_{\rm th}^2 / \boldsymbol{\varsigma}_{1\text{D}}^2}}{ \frac{v_{\rm th}^2}{\boldsymbol{\varsigma}_{1\text{D}}^2}\left(1 + \frac{v_{\rm th}^2}{\boldsymbol{\varsigma}_{1\text{D}}^2}\right)} \,.
\end{equation}

Eq. \ref{eq:3.10_a} shows that the dissipative or collapse time scale is inversely proportional to the local dark matter density. This follows from the higher interaction rate in denser regions. Hence, more inelastic scatterings allow the kinetic energy to be removed more rapidly (given that $v_{\rm th} \, \sim \boldsymbol{\varsigma}_{1\text{D}}$ for the halo). Consequently, the inner halo cools and contracts faster than its outskirts, naturally driving an inside-out evolution in which the central region becomes progressively denser while the outer halo is comparatively less affected. Similarly, $t_{\rm diss}\propto(\sigma^\prime/m)^{-1}$, since increasing the inelastic self-interaction cross-section enhances the cooling rate and therefore accelerates core collapse. 

The dependence of $t_{\rm diss}$ on the local 1D velocity dispersion ($\boldsymbol{\varsigma}_{1\text{D}}$) and the velocity threshold ($v_{\rm th}$) is more subtle. In Eq. \ref{eq:3.10_a}, $C \propto \boldsymbol{\varsigma}_{1\text{D}}\, f(x)$ where $f(x)=x^2\,(1+x^2)\,e^{-x^2}$ and $x=v_{\rm th}/\boldsymbol{\varsigma}_{1\text{D}}$. At fixed $x$, the cooling rate therefore increases with $\boldsymbol{\varsigma}_{1\text{D}}$, giving a shorter $t_{\rm diss}$ in dynamically hotter regions. However, the dependence on $x$ is non-monotonic because cooling is determined by two competing effects: the number of dissipative collisions and the kinetic energy lost in each collision. For $x\gg1$, each dissipative collision can remove more energy, but such collisions become exponentially rare, giving $f(x)\sim x^4e^{-x^2}$ and hence a very long $t_{\rm diss}$. This corresponds to the elastic-SIDM limit, where dissipative effects become negligible. Conversely, for $x\ll1$, almost all collisions can satisfy the dissipative condition, but the energy lost per collision becomes small, giving $f(x)\sim x^2$ and again a long $t_{\rm diss}$. Thus, the dissipative effect is strongest at an intermediate threshold velocity: $f(x)$ reaches its maximum at $x\simeq1.27$, corresponding to $v_{\rm th}\simeq1.27\boldsymbol{\varsigma}_{1\text{D}}$ and the most efficient cooling and the fastest gravothermal collapse.

\section{Validation test}
\label{NFW_a}
Three halos with masses ranging from dwarf to cluster masses are simulated identically to those in \cite{Huo:2019yhk}. For cluster halo $M_{\rm vir} = 1.0 \times 10^{15}\, \rm M_\odot$ , $r_s = 504\, \mathrm{kpc}$, and $ \rho_s= 6.25 \times 10^5\, \rm M_\odot/kpc^3$. For the MW halo, $M_{\rm vir} = 1.43 \times 10^{12}\, \mathrm{M_{\odot}} $, $r_s = 33.4\, \mathrm{kpc}$, and $\rho_s = 3.13 \times 10^6 \, \rm M_{\odot}/kpc^3 $. Dwarf halo $M_{\rm vir}=6.28\times10^{10}\, \mathrm{M_\odot}$, $r_s= 7.58\, \mathrm{kpc}$ and $\rho_s = 1.17 \times 10^7 \,\mathrm{M_{\odot}/kpc^3}$. The initial conditions were generated using the publicly available SpherIC code \cite{Garrison-Kimmel:2013yys}. The cutoff radius was $ 7.8r_s$ for all halos. The total number of simulated particles was $2 \times 10^6$, and the gravitational softening lengths were $44 \,\mathrm{pc}$, $125 \,\mathrm{pc}$, and $1.9\,\mathrm{kpc}$ for dwarf, MW, and cluster halos, respectively. We ran eSIDM with $\sigma/m=\cmg{1}$ and $\sigma/m=\cmg{2}$ for $10\,\mathrm{Gyr}$ for all halos and dSIDM simulations with $\sigma/m =\sigma^\prime/m=\cmg{2}$ for all halos and $v_{\rm th}$ of $1000 \, \mathrm{km/s}$, $150 \, \mathrm{km/s}$, and $50 \, \mathrm{km/s}$ for cluster, MW, and dwarf mass halos, respectively, using \textsc{Gadget-2} code. The dSIDM simulations were run until a density profile steeper than the initial NFW profile was achieved. 

\begin{figure}[t]
    \centering
    \includegraphics[width=\textwidth]{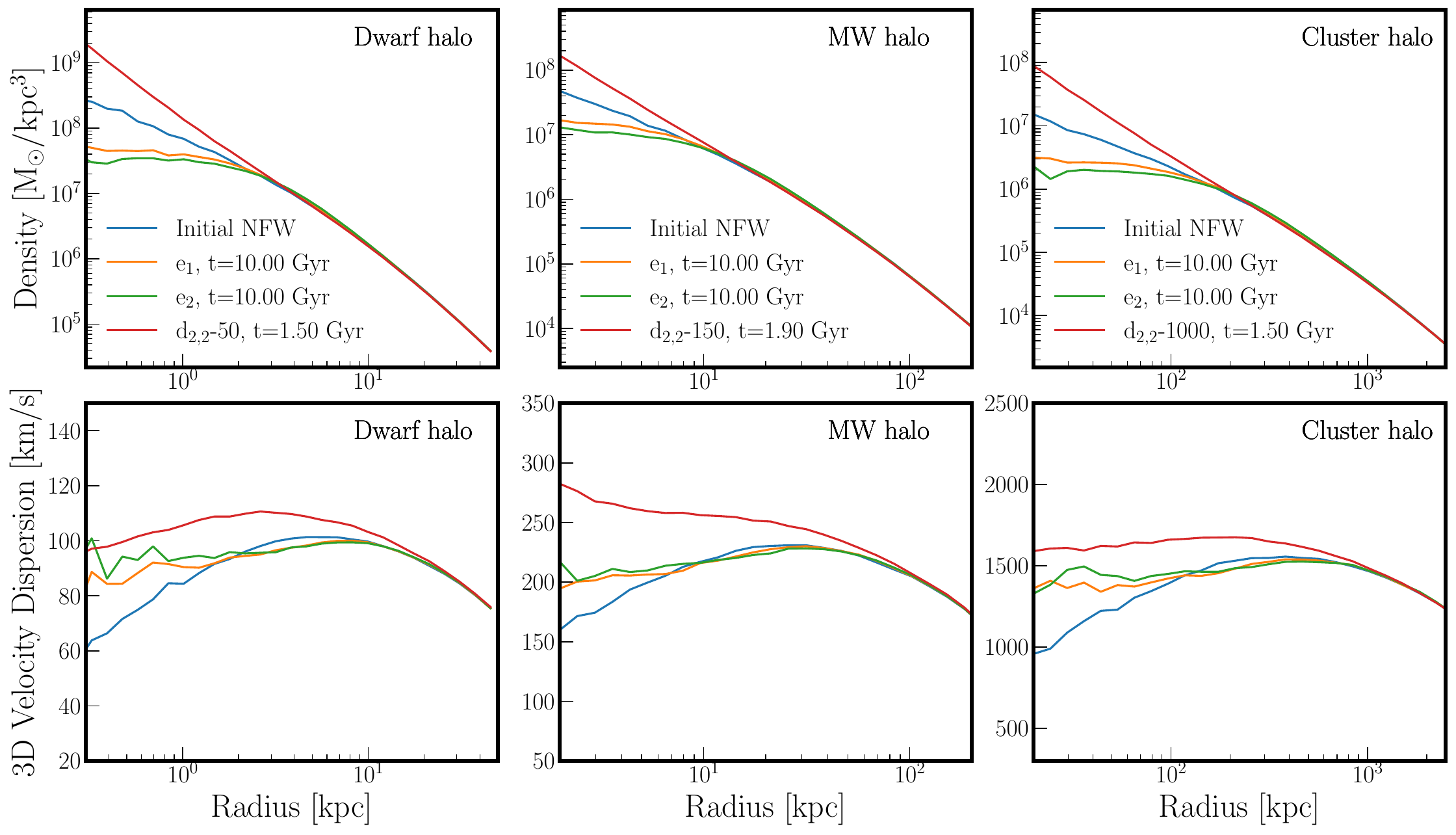}
    \caption{Top row: Density vs. distance from the center of the halo for dwarf, Milky Way, and cluster halos. Bottom row: 3D velocity dispersion vs. distance from the center of the halo for dwarf, Milky Way, and cluster halos. We include an initial NFW halo (blue), eSIDM $\sigma/m=\cmg{1}$ (orange) ran till $t = 10\,\mathrm{Gyr}$, eSIDM $\sigma/m=\cmg{2}$ (green) run till $t = 10\,\mathrm{Gyr}$, and $\mathrm{d}_{2,2}$-$v_{\rm th}$ (red) where $v_{\rm th}$ is $50$, $150$, and $1000\, \mathrm{km/s}$ for dwarf, MW, and cluster halos, respectively. Dissipative models were run until the density profiles of the inner regions of the halos became steeper than those of the initial NFW halo.}
    \label{fig:iso}
\end{figure}

The density and velocity-dispersion profiles of the isolated cluster, Milky Way, and dwarf halos were evolved using both elastic and dissipative SIDM models (Figure \ref{fig:iso}). As expected, the eSIDM simulations develop thermalized cores, while the dSIDM simulations undergo gravothermal core collapse within a few Gyr. To validate our implementation, we compare the collapse times inferred from the evolution of the density profiles with those reported in \cite{Huo:2019yhk}. For cluster- and Milky Way-scale halos, collapse occurs at $t\simeq1.5$ and $1.9\, \mathrm{Gyr}$, respectively, compared to $1.7$ and $1.9\, \mathrm{Gyr}$ in \cite{Huo:2019yhk}. The dwarf-scale case shows a discrepancy: collapse occurs at $t\simeq1.5\, \mathrm{Gyr}$ in our simulations, compared to $\sim7\, \mathrm{Gyr}$ in \cite{Huo:2019yhk}, which may arise from differences in the implementation of self-interactions and warrants further investigation.

\begin{figure}[t]
    \centering
    \includegraphics[width=\textwidth]{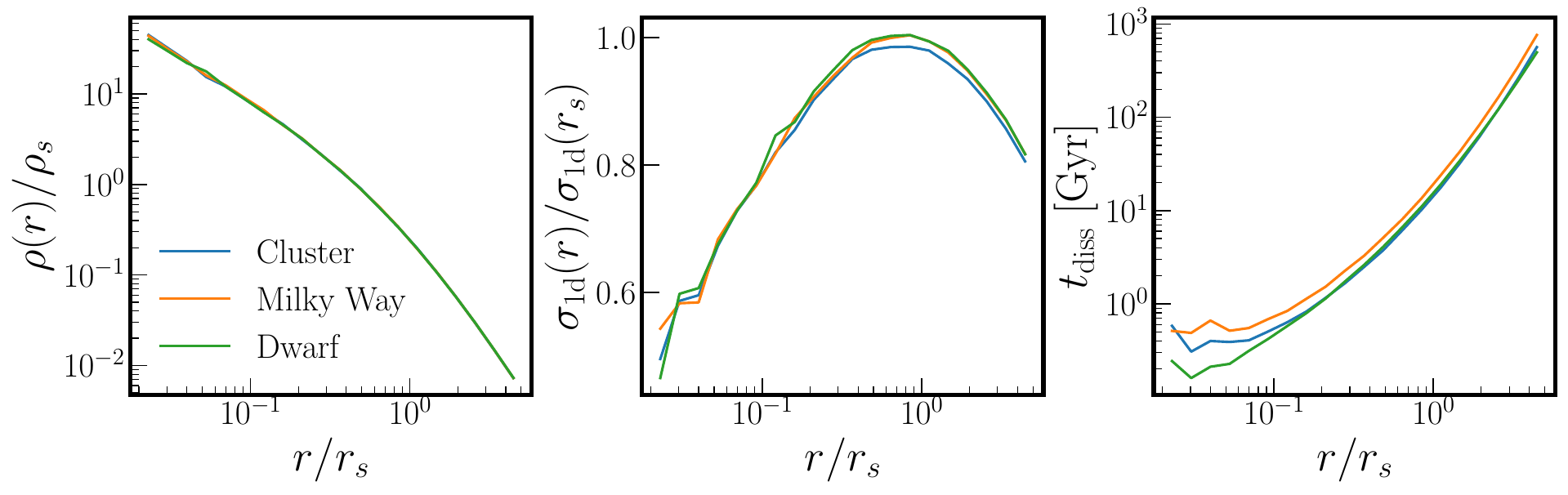}
    \caption{The left plot shows the normalized density profile of the initial cluster, Milky Way, and dwarf mass NFW halos vs. the ratio of distance from the center of the halo to the scale radius of the corresponding halo. The middle plot shows the normalized 1D velocity dispersion profile. Overlap of the normalized profiles with identical concentration ($c \simeq 5.1$) indicates that the halos are scaled versions of each other. The right plot shows the dissipation timescale across different halo length scales. $t_{\rm diss}$ is of the same order for all the cases, with deviation only in the innermost region of the halo. This is in agreement with the steepening of the density profile around the same time across various halo masses.}
    \label{fig:t_diss}
\end{figure}

The first two panels of Figure \ref{fig:t_diss} show the initial NFW density profile normalized by the characteristic density $\rho_s$ and the one-dimensional velocity dispersion normalized by its value at the scale radius, both as functions of $r/r_s$. The profiles for the cluster, Milky Way, and dwarf halos overlap closely, indicating that they are scaled realizations of the same underlying NFW structure. Their similar concentration, $c=R_{\rm vir}/r_s\simeq5.1$, further shows that the three halos probe comparable dynamical regimes despite spanning several orders of magnitude in mass.
We then used these measured density and velocity-dispersion profiles to evaluate the analytical dissipative timescale of Eq. \ref{eq:3.10}. The resulting $t_{\rm diss}$ profiles, shown in the right panel of Figure \ref{fig:t_diss}, are broadly similar across the three halo masses, with the dwarf halo having a shorter central timescale and the Milky Way halo having a slightly longer timescale over most radii. In the strongly dissipative regime, $\sigma^\prime/m\gtrsim\cmg{1}$ and $v_{\rm th}\sim\boldsymbol{\varsigma}_{1\text{D}}$, dissipative energy loss dominates the thermal evolution, making $t_{\rm diss}$ a useful estimate of the timescale for gravothermal evolution. The shorter central timescale of the dwarf halo therefore implies faster energy loss and earlier collapse, while the longer timescale of the Milky Way halo is consistent with its later collapse. This agrees with the simulations, in which the cluster and dwarf halos collapse at $t\simeq1.5\, \mathrm{Gyr}$, compared to $t\simeq1.9\, \mathrm{Gyr}$  for the Milky Way halo.

The behavior of the analytical dissipation timescale follows directly from the measured density and velocity-dispersion structure of the halos and is therefore a physical consequence of the dissipative interaction model rather than a manifestation of numerical noise. Although the detailed evolution of a halo is influenced by the coupled effects of dissipation and self-gravity, the close correspondence between the analytically predicted dissipation timescales and the gravothermal evolution observed in N-body simulations provides an additional, independent validation of the dissipative scattering implementation.

\section{Phase Space}
\label{app: logPhaseSpace}
\begin{figure}[t]
    \centering
    \includegraphics[width=\linewidth]{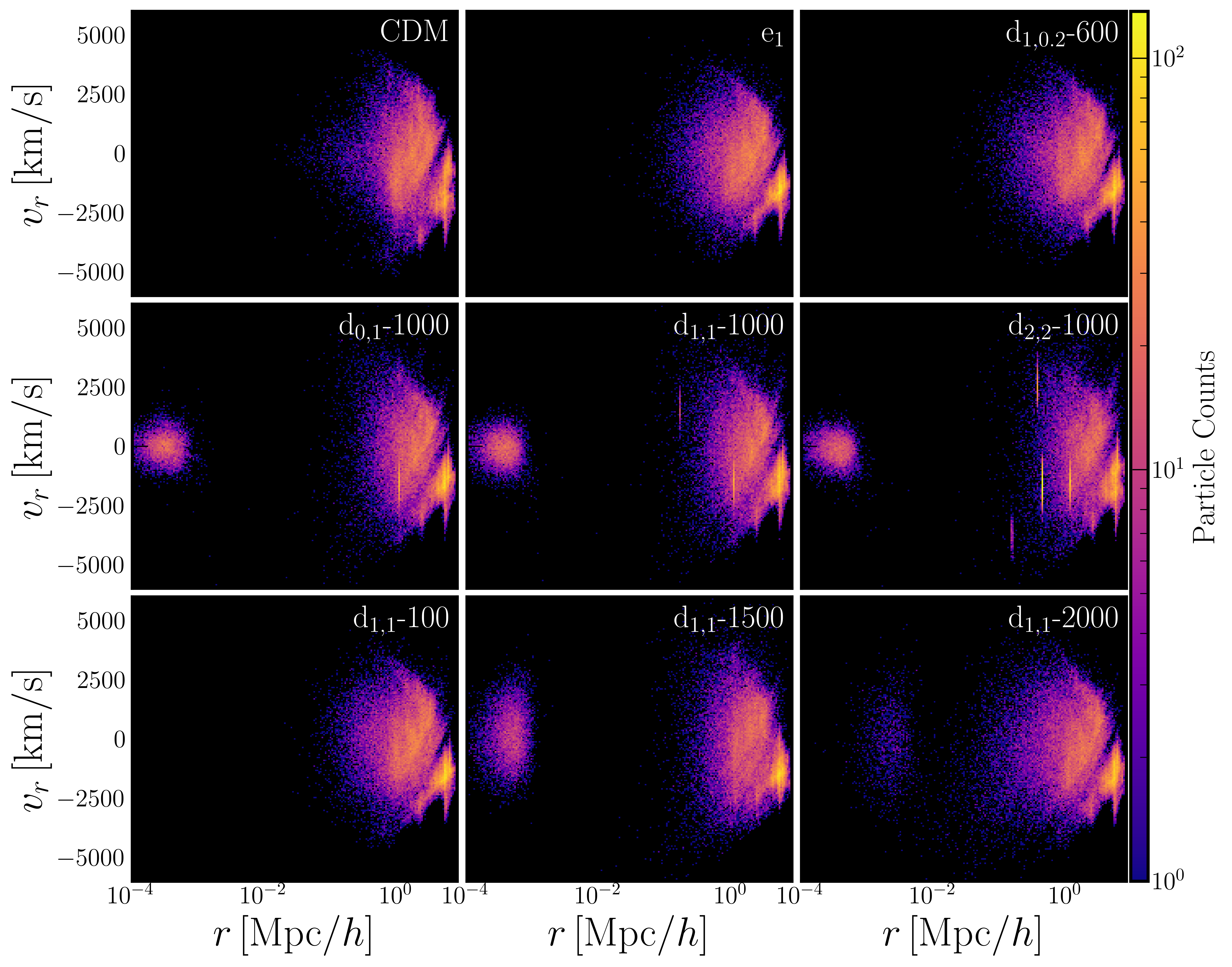}
    \caption{Phase space plot of radial velocity and radial distance from the center of the second most massive halo. Here, the x-axis is log-spaced. All dissipative models except $\dSIDM{1}{0.2}{600}$ and $\dSIDM{1}{1}{100}$ show a blob of particles in the inner region of the halo, which indicates a core-collapsed region.}
    \label{fig:4}
\end{figure}

For better visualization, the phase-space distribution as in Figure \ref{fig:3} is plotted with the x-axis taken on a log scale. Figure \ref{fig:4} further solidifies our inference that the central region has a collapsed core and is confined within a very small $r$. Notice that even in the dissipative model with a large $v_{\rm th}=2000 \,\mathrm{km/s}$, a very faint blob of particles is present between $10^{-3}$ and $\Mpc{10^{-2}}$ from the center of the halo. Although $\dSIDM{1}{0.2}{600}$ and $\dSIDM{1}{1}{100}$ are exceptions, as they lie in the elastic limit of the dissipative model for the most massive halo, there is no core-collapse in these cases.

\section{Power spectrum}
\label{sec: Power spectrum}
The matter power spectrum is an important tool for studying the clustering of matter density fields at various scales. The power spectrum provides information on the distribution of matter across different scales, with larger values of $P(k)$ indicating greater clustering on that scale. The power spectrum for the dark matter models studied in this work was created using simulation snapshots at redshift $z=0$ using the \textsc{Pylians3} \cite{Pylians} Python package. Although the power spectrum may not contain all the information about the matter distribution at small scales, where non-linear effects are more prevalent at low redshift, it is still worthwhile to look for any significant difference in the matter power spectrum introduced due to elastic or dissipative self-interactions between dark matter particles. 

\begin{figure}[t]
    \centering
    \includegraphics[width=\textwidth]{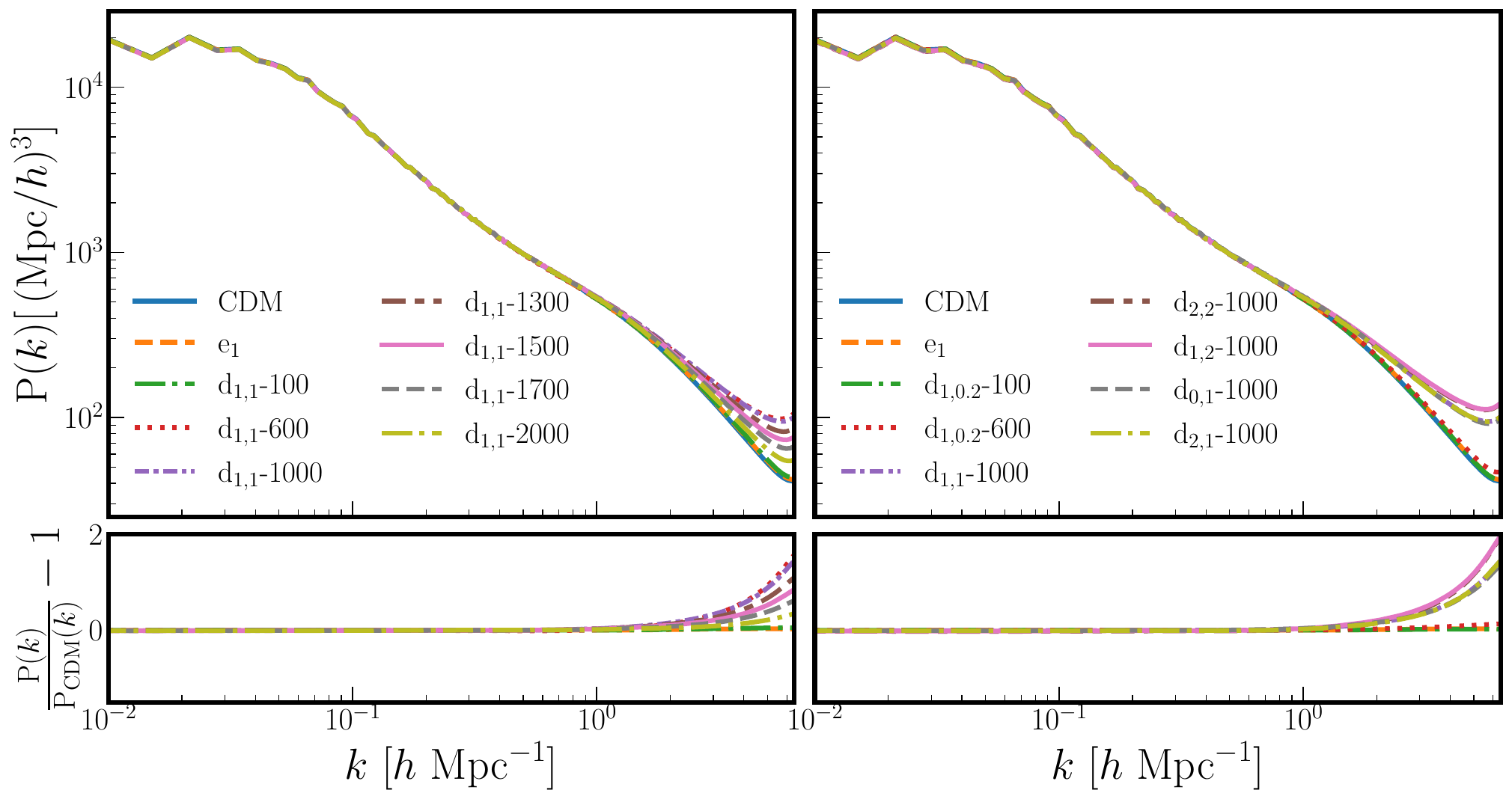}
    \caption{Matter power spectrum of various dark matter models. Power spectrum of CDM (blue) and $\rm e_1$ (orange) are shown in both the left and right panels for reference, while the top left panel shows dSIDM varying $v_{\rm th}$ between $600$ and $2000 \, \mathrm{km/s}$ with constant $\sigma/m=\sigma^\prime/m=\cmg{1}$. The top right panel shows dSIDM with various combinations of $\sigma/m$ and $\sigma^\prime/m$ with constant $v_{\rm th}=1000\, \mathrm{km/s}$. The panel also shows $\dSIDM{1}{0.2}{600}$ and $\dSIDM{1}{0.2}{100}$. The bottom panels show the relative deviation of the Power spectrum for a given dark matter model compared to CDM. We observe a relative boost in the power spectrum of dSIDM models with an increase in $\sigma^\prime/m$ and with a decrease in $v_{\rm th}$ till $v_{\rm th}= 600 \, \mathrm{km/s}$. Further decreasing will lead to a curve identical to $\rm e_1$.}
    \label{fig:power}
\end{figure}

Figure \ref{fig:power} shows the matter power spectrum of various dark-matter models. The matter power spectrum for $\rm e_1$ appears to be similar to that of CDM, even at small scales. In contrast, all dissipative self-interacting models exhibit enhanced power at $k$-scales larger than $k\approx2 \, h/\mathrm{Mpc}$, corresponding to a length scale around $\Mpc{3}$ or smaller. The effect of $v_{\rm th}$ is quite evident in Figure \ref{fig:power} for $\dSIDM{1}{1}{2000}$; the enhancement is small and diverges from the CDM branch at large $k\approx 3 \, h/\mathrm{Mpc}$ compared to dSIDMs with $v_{\rm th}=1000 \, \mathrm{km/s}$. This can be attributed to the fact that $\dSIDM{1}{1}{2000}$ has less loss of total kinetic energy for a given halo due to a large threshold velocity; therefore, clustering on a small scale is less efficient compared to dSIDM with a smaller $v_{\rm th}$. Among dSIDMs with $v_{\rm th}=1000\, \mathrm{km/s}$, increasing $\sigma^\prime/m$ increases the power on small scales. Core collapse due to dissipation is a source of this power boost on small scales. Note that the effect of $\sigma/m$ is negligible, at least on the scale investigated in this figure.

\section{Dependence on halo accretion rate}
\label{app:accretion}
To test whether the recent mass accretion of a halo affects how its density profile responds to self-interactions, we split the halos by accretion rate and stack each half separately. We used the $z=0$ host halos of the CDM simulation with
$\Msun{10^{14}} \le M_{\rm vir} \le \Msun{2\times10^{14}}$. For each halo, we follow the main progenitor branch of the \textsc{Consistent Trees} merger tree back in time and find $M_{\rm vir}$ at $a=0.84$. The accretion rate is
\begin{equation}
  \dot{M} = \frac{M_{\rm vir}(a=1) - M_{\rm vir}(a=0.84)}{\Delta t},
\end{equation}
where $\Delta t \simeq 2.3$~Gyr is the cosmic time between the two epochs for our cosmology. Halos whose main branch does not extend back to $a=0.84$ are excluded.
Each CDM halo is matched to a halo in each of the other simulations. Candidate halos in other simulations must lie within $\Mpc{0.5}$ of the CDM halo center. We accept the candidate for which at least 30 particles inside the $R_{\rm vir}$ of the CDM halo also lie inside the candidate's $R_{\rm vir}$ (both spheres are centered on the respective halo and counted among the particles of the other simulation). If there are multiple candidates, we choose the one with more matched particles in the core region. 
We retained only CDM halos that have matches in all simulations, leaving $23,416$ halos.
The matched CDM halos are ranked by $\dot{M}$ and split at the median into a low-accretion and a high-accretion group of $11,708$ halos each. The matched halos in the simulations $\rm e_1$ and $\dSIDM{1}{1}{1000}$ inherit the label of their CDM counterpart, so both groups contain the same halos in each model. 

\begin{figure}[t]
		\centering
		\includegraphics[width=\textwidth]{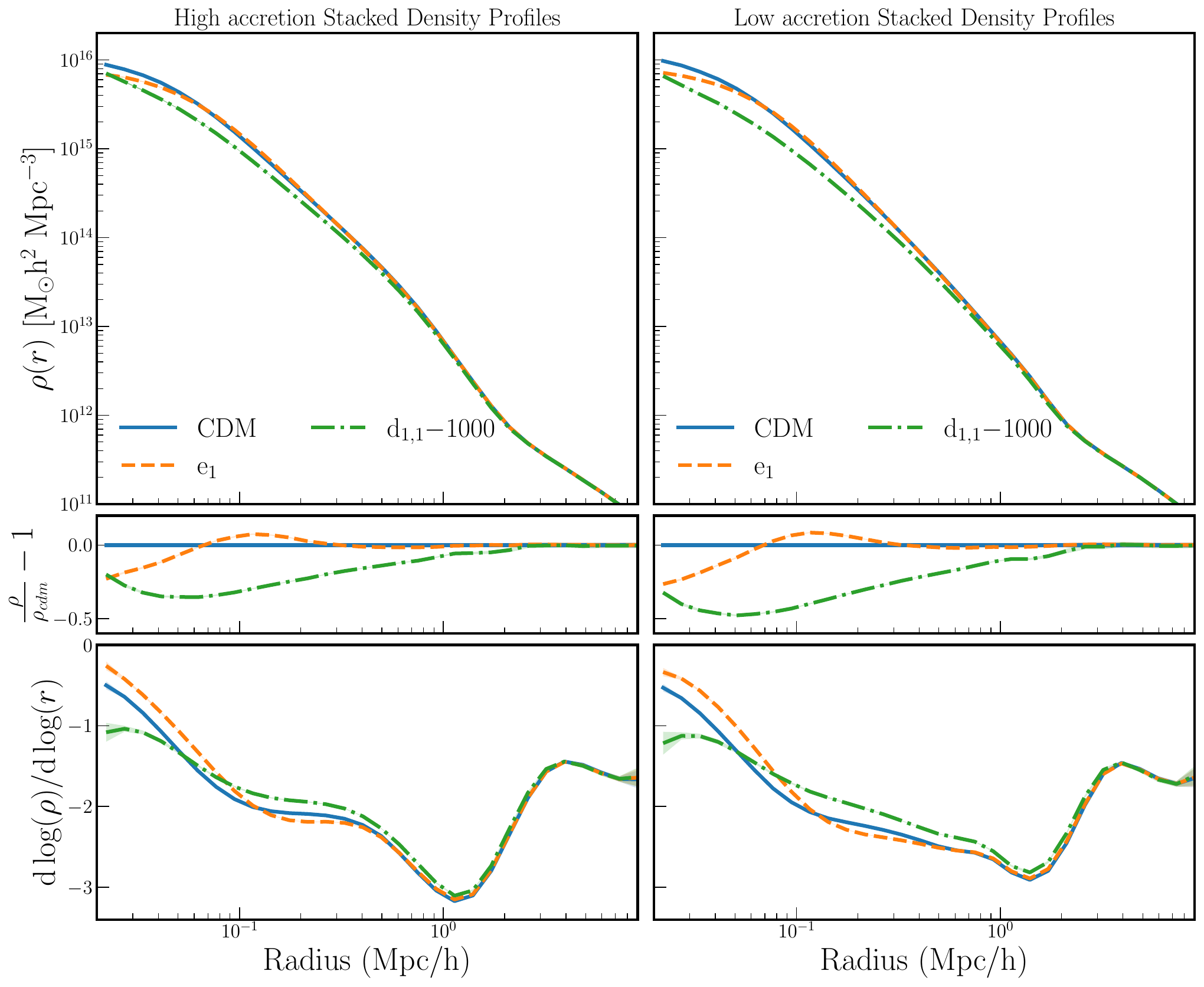}
		\caption{Stacked density profiles of the halos with $\Msun{10^{14}}\le M_{\rm vir}\le \Msun{2\times10^{14}}$, split at the median CDM accretion rate between $a=0.84$ and $a=1$ into a high (left) and a low (right) accretion group. The matched halos in the $\rm e_1$ and $\dSIDM{1}{1}{1000}$ simulations belong to the same group as their CDM counterparts. Top: density. Middle: density relative to CDM, $\rho/\rho_{\rm cdm}-1$. Bottom: logarithmic slope ${\rm d}\log\rho/{\rm d}\log r$. The shaded regions indicate the $1\sigma$ standard error of the mean.}
        \label{fig:app_accretion}
\end{figure}

Figure \ref{fig:app_accretion} shows the stacked profiles of the high- and low-accretion groups. In both groups, $\rm e_1$ halos are less dense than CDM in the inner region by $\sim 25\%$ at $r\simeq\Mpc{0.03}$, and slightly denser around $\Mpc{0.1}<r<\Mpc{0.2}$. In contrast, $\dSIDM{1}{1}{1000}$, for the high-accretion group, the density is suppressed by up to $\sim40\%$ over $\Mpc{0.03}<r<\Mpc{0.09}$, while the suppression reaches up to $\sim50\%$ over the same range for the low-accretion group. As discussed previously, stronger suppression at these radii is associated with greater transfer of matter toward the central region and, hence, a more cuspy core collapse.

Halo concentration and recent accretion rate are anti-correlated, because late-forming halos are both less concentrated and still accreting. Thus, the low-accretion halos, which typically form earlier, have had more time for dissipative self-interactions to operate and develop a denser central region than the relatively recently formed high-accretion halos. The stronger suppression seen in low-accretion $\dSIDM{1}{1}{1000}$ is consistent with this picture.

This analysis shows that the halo formation history and recent accretion play important roles in determining the structural impact of dissipative self-interactions.

\section{Mass Enclosed}
\label{app:mass_enc}
\begin{figure}[t]
		\centering
		\includegraphics[width=\textwidth]{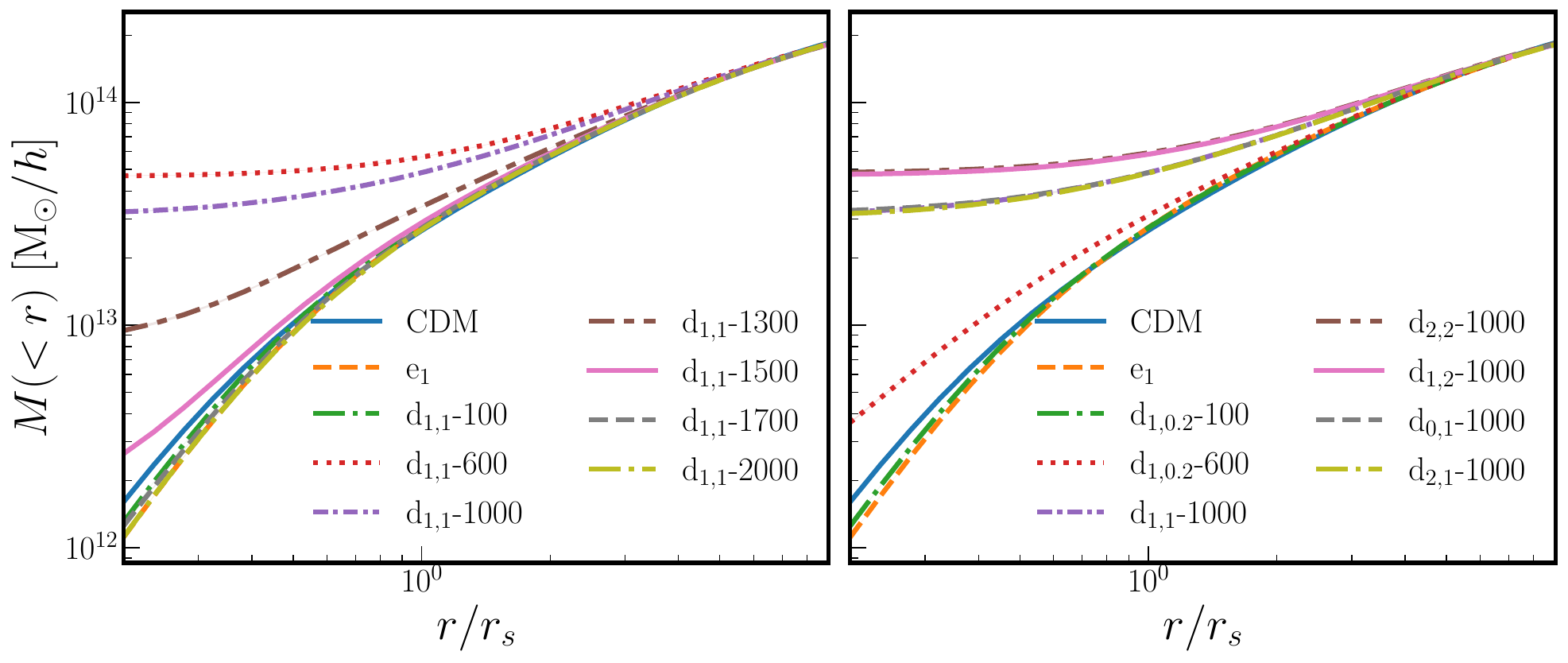}
		\caption{Stacked Mass enclosed profile of cluster size halos of mass $1\mbox{-}2 \times \Msun{10^{14}}$. The average scale radius of stacked halos is $\Mpc{0.178}$. This validates our claim that dSIDMs have a steeper density profile in the inner region due to the larger mass enclosed at those scales; i.e., mass from intermediate scales is transferred inwards in dSIDM models and not outwards, whereas at large scales the mass-enclosed profile matches. The shaded regions indicate the $1\sigma$ standard error of the mean.}
		\label{fig:mass enclose}
\end{figure}

To further test the interpretation of the density and velocity-dispersion profiles of cluster-sized halos, we examine the stacked enclosed mass, $M(<r)$, as a function of $r/r_s$ (Figure \ref{fig:mass enclose}). The enclosed-mass profiles directly demonstrate that suppression of the density at intermediate radii, $0.2r_s<r<r_s$, results from radial redistribution of matter toward smaller scales rather than a loss of total halo mass. Elastic self-interactions transfer heat outward and redistribute matter relative to CDM, producing a lower enclosed mass at small radii, while increasing the dissipative energy loss reverses this behavior: as $v_{\rm th}$ decreases and more inelastic scattering occurs, matter is driven inward by dissipative contraction, producing an excess of enclosed mass relative to CDM at small and intermediate radii. The same trend is strengthened by increasing $\sigma^\prime/m$, which increases energy loss and, therefore, inward redistribution of matter.

The redistribution is confined primarily to the inner halo, as the enclosed masses converge on large scales, demonstrating that the total halo mass is conserved while its radial distribution changes. At very low $v_{\rm th}$, dissipative cooling becomes inefficient once $v_{\rm th}\ll\boldsymbol{\varsigma}_{1\text{D}}$, and the system approaches the elastic SIDM limit; this explains why $\dSIDM{1}{1}{100}$ has less enclosed mass than CDM at small radii. Similarly, $\dSIDM{1}{0.2}{100}$ remains close to the elastic limit for cluster-sized halos, whereas $\dSIDM{1}{0.2}{600}$ produces a measurable excess of enclosed mass even at intermediate radii, consistent with its steeper density profile. Thus, the enclosed-mass profiles provide a direct consistency check: the changes inferred from the density- and velocity-dispersion profiles are quantitatively consistent with a redistribution of matter driven by dissipative gravothermal evolution.

\section{Shape of the halos}
\label{app: Shape of halos}
We investigate how elastic and inelastic self-interactions shape the halo. For this purpose, all halos in the mass range of $1\mbox{-}2 \times \Msun{10^{14}}$ were taken from the simulation. The particles in each halo are binned by their distance from the center of the halo, thus forming spherical shells. For each spherical shell, we compute the unweighted quadrupole tensor, 
\begin{equation}
    I^\alpha_{\mu \nu} = \sum_i x_{i,\mu}x_{i,\nu},
    \label{eq:12}
\end{equation}
where we sum all the particles represented by $i$ in a given spherical shell $\alpha$. $\mu$ and $\nu$ represent the axes. Let $\lambda_1$,$\lambda_2$ and $\lambda_3$ be the square root of the eigenvalues of $I^\alpha_{\mu \nu}$ such that $\lambda_1 \geq\lambda_2\geq\lambda_3$. Then we computed the stacked axis ratios $\lambda_2/\lambda_1$ and $\lambda_3/\lambda_1$ by first calculating them in each spherical shell of the halo and then averaging over all halos in the aforementioned mass range. A larger axis ratio implies a rounder halo. This has been extensively studied for self-interaction in the elastic scattering cross-section \cite{Banerjee:2019bjp}. 

\begin{figure}[t]
    \centering
    \includegraphics[width=\linewidth]{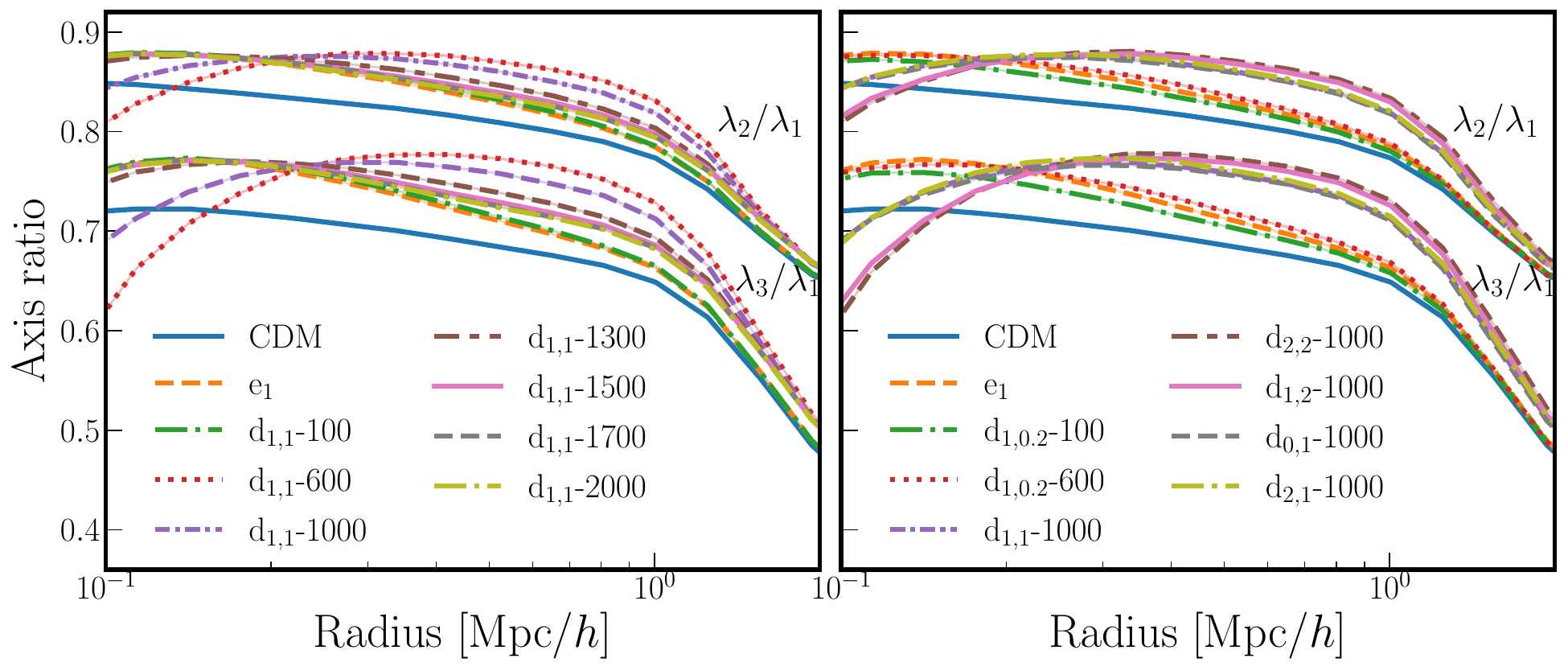}
    \caption{Ratio of the square roots of the second largest to the largest eigenvalue ($\lambda_2 /\lambda_1$ ) and smallest
to the largest eigenvalues ($\lambda_3 /\lambda_1$ ) of the unweighted quadrupole tensor of halos. The shaded regions indicate the $1\sigma$ standard error of the mean.}
    \label{fig:8}
\end{figure}

We were able to match the CDM and $\rm e_1$ results to existing literature (Figure \ref{fig:8}). The $\rm e_1$ forms rounder halos than CDM. The axis ratio of these two starts to diverge at the radii $\approx \Mpc{1}$, which is just smaller than the splashback radius. Halos with dSIDMs have a larger axis ratio compared to CDM and $\rm e_1$ except for the strong dissipative case. For strong dissipative cases, the axis ratio is greater than in CDM and $\rm e_1$ at scales greater than $\Mpc{0.3}$. At these scales, the halos are rounder. In the left panel of Figure \ref{fig:8}, the dSIDMs have rounder halos.  Interestingly, the curve of $\dSIDM{1}{1}{2000}$ does not follow $\rm e_{1}$, as seen in the case of the stacked density and velocity of these cluster-sized halos on these scales. At radii smaller than $\Mpc{0.3}$, these trends begin to shift: $\dSIDM{1}{1}{2000}$ coincides with $\rm e_1$, while dSIDMs with $v_{\rm th}=1000\, \mathrm{km/s}$ become increasingly elliptical. Now, for the right panel of Figure \ref{fig:8}, a larger $\sigma^\prime/m$ yields larger axis ratios on scales larger than $\Mpc{0.3}$. Furthermore, in the inner regions of the halo, the axis ratio decreases in dSIDMs with $v_{\rm th}=1000\, \mathrm{km/s}$, and this decrease occurs rapidly, even below the CDM curve. This indicates a highly elliptical core-collapsed region. We inferred that the dSIDM models have an elliptical, core-collapsed inner region, while the outer regions are more spherical. The method used in this analysis to determine the halo shape employs an unweighted quadrupole tensor. The use of the weighted moment-of-inertia tensor and shape tensor \cite{Shen:2021frv} is well documented in the literature. To assess the robustness of our results, we examined axis ratios from \textsc{Rockstar}. These are obtained from the eigenvalues of the weighted moment-of-inertia tensor, but they are evaluated for the whole halo rather than as a function of distance from the halo center; still, they can provide valuable insight. Consistent with our results, the dissipative SIDM produces rounder halos than CDM and eSIDM. 

%% [A] Recommended: using JHEP.bst file
\bibliographystyle{JHEP}
\bibliography{biblio.bib}

%% or
%% [B] Manual formatting (see below)
%% (i) We suggest to always provide author, title and journal data or doi:
%% in short all the informations that clearly identify a document.
%% (ii) please avoid comments such as "For a review'', "For some examples",
%% "and references therein" or move them in the text. In general, please leave only references in the bibliography and move all
%% accessory text in footnotes.
%% (iii) Also, please have only one work for each \bibitem.

% \begin{thebibliography}{99}

% \bibitem{a}
% Author,
% \emph{Title},
% \emph{J. Abbrev.} {\bf vol} (year) pg.

% \bibitem{b}
% Author,
% \emph{Title},
% arxiv:1234.5678.

% \bibitem{c}
% Author,
% \emph{Title},
% Publisher (year).

% \end{thebibliography}
\end{document}